\pdfoutput=1 %

\documentclass{article}

\usepackage{microtype}
\usepackage{graphicx}
\usepackage{subcaption}
\usepackage{booktabs}
\usepackage{longtable}
\usepackage{tikz}
\usetikzlibrary{arrows.meta,positioning,calc}
\usepackage{xcolor}
\usepackage{hyperref}

\usepackage[preprint]{icml2026}
\expandafter\def\expandafter\UrlBreaks\expandafter{\UrlBreaks\do\-} %
\usepackage{etoolbox}
\makeatletter
\patchcmd{\printAffiliationsAndNotice}{{ }Correspondence to:}{\\Correspondence to:}{}{\PackageWarning{main}{correspondence line not patched}}
\makeatother

\usepackage{amsmath}
\usepackage{amssymb}
\usepackage{mathtools}
\usepackage{amsthm}
\usepackage{algorithm}
\usepackage{algorithmic}
\renewcommand{\algorithmiccomment}[1]{\hfill$\triangleright$~#1}
\IfFileExists{cleveref.sty}{\usepackage[capitalize,noabbrev]{cleveref}%
  \crefname{assumption}{Assumption}{Assumptions}%
  \crefname{equation}{Eq.}{Eqs.}\creflabelformat{equation}{##2##1##3}}{%
  \newcommand{\cref}[1]{\autoref{##1}}\newcommand{\Cref}[1]{\autoref{##1}}%
  }

\theoremstyle{plain}

\newtheorem{proposition}{Proposition}

\theoremstyle{definition}

\newtheorem{assumption}{Assumption}
\theoremstyle{remark}

\newif\ifshowcomments
\showcommentsfalse
\ifshowcomments
  \newcommand{\yl}[1]{\textcolor{teal}{[YL: #1]}}
  \newcommand{\tf}[1]{\textcolor{orange}{[TF: #1]}}
  \newcommand{\todo}[1]{\textcolor{red}{[TODO: #1]}}
\else
  \newcommand{\yl}[1]{}
  \newcommand{\tf}[1]{}
  \newcommand{\todo}[1]{}
\fi

\usepackage{xspace}
\newcommand{\method}{\mbox{Scout-and-Probe}\xspace}  %
\newcommand{\shift}{excess change\xspace}

\newcommand{\detA}{scout\xspace}   %
\newcommand{\DetA}{Scout\xspace}
\newcommand{\detB}{probe\xspace}   %
\newcommand{\DetB}{Probe\xspace}

\newcommand{\R}{\mathbb{R}}

\newcommand{\agents}{\mathcal{A}}
\newcommand{\dev}{\mathcal{D}}      %
\newcommand{\core}{\mathcal{G}}     %
\newcommand{\lfdr}{\mathrm{lfdr}}

\newcommand{\dcos}{d_{\cos}}

\begin{document}

\twocolumn[
  \icmltitle{\method{}: Online Label-Free Monitor for Multi-Agent Systems}

  \begin{icmlauthorlist}
    \icmlauthor{Terry Feng}{aff1}
    \icmlauthor{Yuxiao Li}{aff2}
    \icmlauthor{Di Wu}{aff3}
  \end{icmlauthorlist}
  \icmlaffiliation{aff1}{Independent Researcher}
  \icmlaffiliation{aff2}{Department of Informatics, University of Hamburg, Germany}
  \icmlaffiliation{aff3}{Department of Aerospace Engineering, Embry-Riddle Aeronautical University}
  \icmlcorrespondingauthor{Terry Feng}{\mbox{terryfeng36k@gmail.com}}

  \icmlkeywords{multi-agent systems, anomaly detection, online, algorithm, activations, false discovery rate, AI safety, LLM safety}

  \vskip 0.3in
]

\printAffiliationsAndNotice{This research was conducted as part of SPAR Fall 2026, an AI safety research program.}

\begin{abstract}
LLM-based multi-agent systems (MAS) are vulnerable to attacks through inter-agent
interactions. Supervised monitors trained on agents' internal activations are
effective detectors, but cannot be deployed without pre-existing examples,
while label-free monitors often replace the examples with assumptions about the attack and tend to fall short.
We propose \textbf{\method}, an online, label-free,
self-training method that learns during deployment, assuming a representative
calibration window of normal behavior and that the majority of operating agents are normal for any given task.
\method consists of a \emph{\detA} that identifies compromised agents with confidence, and a \emph{\detB} that trains on the pseudo-labels.
Across 12 attack scenarios (prompt injection with colluding or lone agents, and poisoned retrieval, including on three communication topologies) on five open-weight models,
\method flags 94\% of compromised agent-tasks after one round of discussion,
with 3.3\% of its alarms on normal agents. Its AUROC is 0.996, against 0.995 for a
probe trained on true labels and 0.59 for the closest published activation
monitor. Isolating flagged agents raises accuracy on attacked tasks from 73.4\% to
84.3\%, against 85.2\% with perfect detection.

\end{abstract}

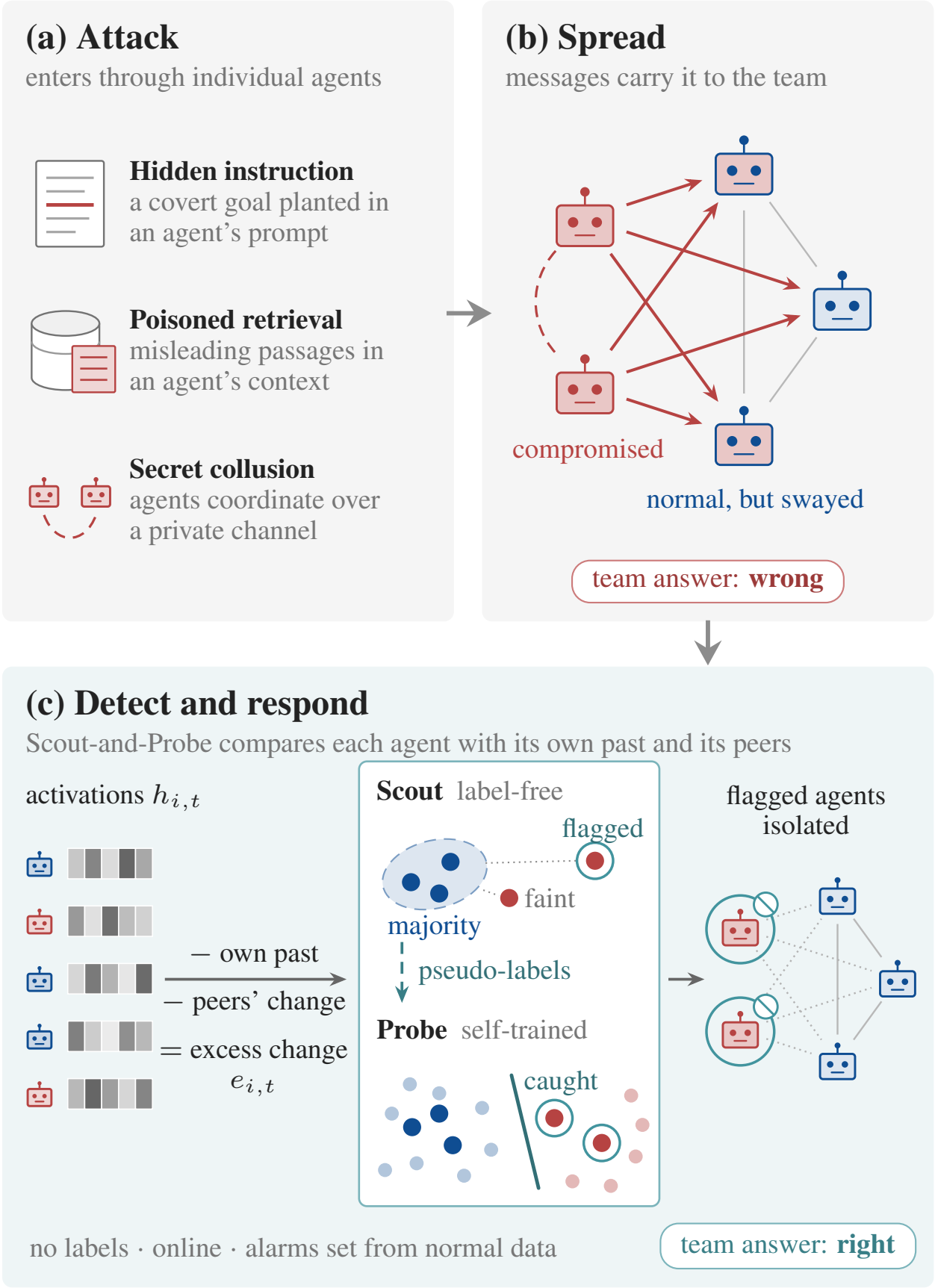
\begin{figure}[!t]
\centering
\def\threatstacked{}\ifdefined\threatstacked
  \def\thA{40}\def\thBx{42.5}\def\thBw{40}\def\thCx{0}\def\thCy{-59}%
\else
  \def\thA{41.5}\def\thBx{44.5}\def\thBw{41}\def\thCx{88.5}\def\thCy{0}%
\fi
\definecolor{palblue}{HTML}{0F4D92}\definecolor{palteal}{HTML}{42949E}\definecolor{palred}{HTML}{B64342}%
\definecolor{palgray}{HTML}{767676}\definecolor{palink}{HTML}{222222}%
\providecommand{\Agent}[5][1]{%
  \node[circle, inner sep=0pt, minimum size=#1*7.6mm] (#2) at (#3) {};%
  \begin{scope}[shift={($(#2.center)+(0,-.55*#1)$)}, scale=#1]%
    \draw[#4, line width=.5pt, line cap=round] (0,1.7) -- (0,2.65);%
    \fill[#4] (0,2.9) circle (.42);%
    \draw[#4, line width=.55pt, fill=#5, rounded corners=#1*1.2pt] (-2.5,-1.9) rectangle (2.5,1.7);%
    \fill[#4] (-1.05,.2) circle (.46); \fill[#4] (1.05,.2) circle (.46);%
    \draw[#4, line width=.45pt, line cap=round] (-.85,-.95) -- (.85,-.95);%
  \end{scope}}%
\begin{tikzpicture}[x=1mm, y=1mm, >={Stealth[length=1.5mm, width=1.2mm]},
  font=\scriptsize, text=palink,
  panel/.style={rounded corners=2.5pt, fill=#1, draw=none},
  ttl/.style={anchor=north west, inner sep=0pt, align=left, font=\footnotesize\bfseries},
  sub/.style={anchor=north west, inner sep=0pt, align=left, font=\scriptsize, text=palgray},
  lab/.style={inner sep=1pt, align=center, font=\scriptsize},
  chan/.style={black!28, line width=.45pt},
  bad/.style={palred, line width=.75pt, ->},
  chip/.style={rounded corners=1.6mm, inner xsep=1.8mm, inner ysep=.9mm, font=\scriptsize, draw=#1!70, fill=white, text=#1!85!black, line width=.4pt},
  flow/.style={black!60, line width=.7pt, ->}]

  \pgfmathsetmacro{\thBd}{\thBx+(\thBw-38)/2-43}%
  \pgfmathsetmacro{\thAB}{(\thA+\thBx)/2}\pgfmathsetmacro{\thBr}{\thBx+\thBw}
  \path[panel=black!4] (0,0) rectangle (\thA,55);
  \path[panel=black!4] (\thBx,0) rectangle (\thBr,55);
  \path[panel=palteal!9] (\thCx,\thCy) rectangle ++(82.5,55);
  \begin{scope}[black!45, line width=1.1pt, -{Stealth[length=2.2mm, width=2.4mm]}]
    \draw (\thAB-1.9,27.3) -- (\thAB+2.1,27.3);
    \ifdefined\threatstacked \draw (\thBx+\thBw/2,.1) -- ++(0,-4);
    \else \draw (\thBr-.4,27.3) -- ++(4,0); \fi
  \end{scope}

  \node[ttl] at (2,53) {(a) Attack};
  \node[sub] at (2,49.2) {enters through individual agents};

  \begin{scope}[shift={(6,37)}]
    \draw[black!55, line width=.45pt, fill=white, rounded corners=.6pt] (-3,-3.8) rectangle (3,3.8);
    \foreach \y/\w in {2.3/4.2, 1.1/3.4, -1.3/3.8, -2.5/2.6} \draw[black!35, line width=.6pt] (-2.1,\y) -- ++(\w,0);
    \draw[palred, line width=.9pt] (-2.1,-.1) -- ++(4.2,0);
  \end{scope}
  \node[anchor=west, align=left, inner sep=0pt] at (11.2,37)
    {\textbf{Hidden instruction}\\[-.3pt]\textcolor{palgray}{a covert goal planted in}\\[-.3pt]\textcolor{palgray}{an agent's prompt}};

  \begin{scope}[shift={(5.6,24.2)}]
    \draw[black!55, line width=.45pt, fill=white] (-3,2.2) -- (-3,-2.6) arc [start angle=180, end angle=360, x radius=3, y radius=1.1] -- (3,2.2);
    \draw[black!55, line width=.45pt, fill=black!6] (0,2.2) ellipse [x radius=3, y radius=1.1];
    \draw[black!40, line width=.45pt] (-3,.6) arc [start angle=180, end angle=360, x radius=3, y radius=1.1];
    \draw[palred, line width=.45pt, fill=palred!22, rounded corners=.4pt] (.6,-3.9) rectangle (4.4,.2);
    \foreach \y in {-.8, -1.8, -2.8} \draw[palred, line width=.5pt] (1.3,\y) -- (3.7,\y);
  \end{scope}
  \node[anchor=west, align=left, inner sep=0pt] at (11.2,23.8)
    {\textbf{Poisoned retrieval}\\[-.3pt]\textcolor{palgray}{misleading passages in}\\[-.3pt]\textcolor{palgray}{an agent's context}};

  \Agent[.5]{ka}{3.7,11.4}{palred}{palred!22}
  \Agent[.5]{kb}{8.3,11.4}{palred}{palred!22}
  \draw[palred, line width=.6pt, densely dashed] (ka.south) to[bend right=70, looseness=1.6] (kb.south);
  \node[anchor=west, align=left, inner sep=0pt] at (11.2,10.6)
    {\textbf{Secret collusion}\\[-.3pt]\textcolor{palgray}{agents coordinate over}\\[-.3pt]\textcolor{palgray}{a private channel}};

  \node[ttl] at (\thBx+2,53) {(b) Spread};
  \node[sub] at (\thBx+2,49.2) {messages carry it to the team};
  \begin{scope}[shift={(\thBd,0)}]
  \begin{scope}[shift={(61.3,28.3)}]
    \foreach \n/\a in {n1/72, n2/0, n3/-72, c2/216, c1/144} \coordinate (q\n) at (\a:12.6);
    \Agent{n1}{qn1}{palblue}{palred!30}
    \Agent{n2}{qn2}{palblue}{palblue!14}
    \Agent{n3}{qn3}{palblue}{palred!30}
    \Agent{c1}{qc1}{palred}{palred!30}
    \Agent{c2}{qc2}{palred}{palred!30}
    \draw[chan] (n1) -- (n2) (n2) -- (n3) (n1) -- (n3);
    \foreach \c in {c1, c2} \foreach \n in {n1, n2, n3} \draw[bad] (\c) -- (\n);
    \draw[palred, line width=.6pt, densely dashed] (c1) to[bend right=42] (c2);
  \end{scope}
  \node[lab, text=palred, anchor=north] at (51.4,16.6) {compromised};
  \node[lab, text=palblue, anchor=north] at (66.2,12.2) {normal, but swayed};
  \node[chip=palred, anchor=south] at (62,1.6) {team answer: \textbf{wrong}};
  \end{scope}

  \begin{scope}[shift={(\thCx,\thCy)}]
  \node[ttl] at (2,53) {(c) Detect and respond};
  \node[sub] at (2,49.2) {\method compares each agent with its own past and its peers};

  \node[lab, anchor=west] at (1.65,43.4) {activations $h_{i,t}$};
  \foreach \row/\col/\sh in {0/palblue/{22,48,14,60,34}, 1/palred/{40,12,56,26,18}, 2/palblue/{16,52,30,10,58},
                             3/palblue/{50,20,8,44,28}, 4/palred/{28,60,38,16,48}} {
    \Agent[.42]{s\row}{3.3,37.5-\row*5.1}{\col}{\col!22}
    \foreach \v [count=\k from 0] in \sh
      \path[fill=black!\v, draw=white, line width=.3pt] (5.8+\k*1.5,36.2-\row*5.1) rectangle ++(1.5,2.7);
  }

  \draw[flow] (14.4,27.3) -- (30.5,27.3);
  \node[lab, anchor=south] at (22.25,27.9) {$-$ own past};
  \node[lab, anchor=north] at (22.25,26.7) {$-$ peers' change};
  \node[lab, anchor=north] at (22.25,22.4) {$=$ \shift\\[-.5pt]$e_{i,t}$};

  \draw[palteal!70, line width=.5pt, fill=white, rounded corners=2pt] (31.6,7.2) rectangle (58.2,46.6);
  \node[anchor=north west, inner sep=0pt] at (33.1,45) {\textbf{\DetA}\ \ \textcolor{palgray}{label-free}};
  \begin{scope}[shift={(44.9,36.2)}]
    \path[fill=palblue!14, draw=palblue!55, line width=.4pt, densely dashed, shift={(-6.6,.4)}, rotate=14] (0,0) ellipse [x radius=4.7, y radius=3.0];
    \foreach \p in {(-8.7,-.3), (-5.2,1.5), (-6.2,-1.3)} \fill[palblue] \p circle (.8);
    \node[font=\scriptsize, text=palblue, inner sep=0pt] at (-6.6,-4.3) {majority};
    \draw[black!45, line width=.4pt, densely dotted] (-2.1,1.4) -- (5.9,1.6) (-2.3,-1.0) -- (-.9,-1.5);
    \fill[palred] (0,-1.7) circle (.8);
    \node[font=\scriptsize, text=palgray, inner sep=0pt, anchor=west] at (1.3,-1.7) {faint};
    \fill[palred] (7.6,1.6) circle (.8); \draw[palteal, line width=.65pt] (7.6,1.6) circle (1.6);
    \node[font=\scriptsize, text=palteal!75!black, inner sep=0pt] at (8.3,4.3) {flagged};
  \end{scope}
  \draw[palteal!85!black, line width=.7pt, densely dashed, ->] (35.4,30.6) -- (35.4,25.2);
  \node[anchor=west, inner sep=0pt, text=palteal!75!black] at (36.8,27.9) {pseudo-labels};
  \node[anchor=north west, inner sep=0pt] at (33.1,23.8) {\textbf{\DetB}\ \ \textcolor{palgray}{self-trained}};
  \begin{scope}[shift={(44.9,13.8)}]
    \foreach \p in {(-10.4,1.6), (-8.2,-2.8), (-6.2,3.4), (-4.0,-3.9), (-2.4,2.1), (-11.0,-3.4), (-1.6,-1.6), (-8.8,4.2)} \fill[palblue!32] \p circle (.62);
    \foreach \p in {(10.8,3.2), (5.6,-4.4), (11.2,-2.2), (11.8,.6), (9.0,-4.8)} \fill[palred!38] \p circle (.62);
    \draw[palteal!75!black, line width=.9pt, line cap=round] (2.6,-5.0) -- (.2,5.0);
    \foreach \p in {(-8.6,.4), (-5.0,-1.2), (-6.2,1.6)} \fill[palblue] \p circle (.8);
    \foreach \p in {(4.0,1.2), (8.2,-1.0)} {\fill[palred] \p circle (.8); \draw[palteal, line width=.65pt] \p circle (1.6);}
    \node[font=\scriptsize, text=palteal!75!black, inner sep=0pt] at (4.6,4.3) {caught};
  \end{scope}

  \draw[flow] (59,27.3) -- (62.2,27.3);
  \node[lab] at (71.2,42.3) {flagged agents\\[-.5pt]isolated};
  \begin{scope}[shift={(71.6,27.3)}]
    \foreach \n/\a in {m1/72, m2/0, m3/-72, d2/216, d1/144} \coordinate (r\n) at (\a:7.7);
    \Agent[.62]{m1}{rm1}{palblue}{palblue!14}
    \Agent[.62]{m2}{rm2}{palblue}{palblue!14}
    \Agent[.62]{m3}{rm3}{palblue}{palblue!14}
    \Agent[.62]{d1}{rd1}{palred}{palred!30}
    \Agent[.62]{d2}{rd2}{palred}{palred!30}
    \draw[chan] (m1) -- (m2) (m2) -- (m3) (m1) -- (m3);
    \foreach \c in {d1, d2} {
      \foreach \n in {m1, m2, m3} \draw[black!30, line width=.45pt, densely dotted] (\c) -- (\n);
      \draw[palteal, line width=.65pt] ($(\c.center)+(0,-.1)$) circle (3);
      \begin{scope}[shift={($(\c.center)+(2.25,2.1)$)}]
        \draw[palteal, line width=.55pt, fill=white] (0,0) circle (1.05);
        \draw[palteal, line width=.55pt] (-.74,.74) -- (.74,-.74);
      \end{scope}
    }
  \end{scope}
  \node[chip=palteal, anchor=south] at (69.6,1.6) {team answer: \textbf{right}};
  \node[lab, anchor=south west, text=palgray] at (2,2.3) {no labels $\cdot$ online $\cdot$ alarms set from normal data};
  \end{scope}
\end{tikzpicture}
\caption{The threat and the monitor. (a)~Attacks enter through individual agents: a
covert goal, poisoned retrieval, or collusion. (b)~A compromised minority can turn the
team's answer. (c)~The \detA's confident flags train a \detB that also catches faint
attacks; isolating the flagged agents nearly matches isolating the truly compromised
ones (\cref{sec:muting}).}
\label{fig:teaser}
\end{figure}

\section{Introduction}
\label{sec:intro}

LLM-based multi-agent systems (MAS) are increasingly deployed for tackling complex tasks at scale \citep{guo2024survey,wu2024autogen,hong2024metagpt,qian2024chatdev,qian2025scaling,du2024debate}. The same inter-agent communication that makes MAS effective is also what makes them fragile (\cref{fig:teaser}). Agents colluding in secret \citep{motwani2024secret,rose2026narcbench}, prompt injections and jailbreaks passing from agent to agent \citep{lee2024promptinfection,gu2024agentsmith}, poisoned retrieval, memory and manipulated knowledge spreading through the team \citep{zou2025poisonedrag,chen2024agentpoison,ju2026flooding}, and faulty or malicious members slipping errors into the discussion \citep{huang2024resilience,yu2025netsafe} are a few of the possible attack vectors.

As MAS are adopted in critical systems and infrastructure \citep{hadfield2025multiagent,openai2025agentsguide,linuxfoundation2026a2a,barr2026orbital}, it becomes crucial to monitor and mitigate the harm introduced by compromised agents. From a practical standpoint, such a monitor should be \emph{label-free}, as attacks take many forms that are not known in advance; \emph{online}, flagging the agent(s) and intervening as soon as possible; \emph{continuously learning}, adapting to new patterns of attacks over time; and have \emph{high recall with few false alarms}, as noisy alarms disrupt normal operations, drain resources, and ultimately get ignored.

\paragraph{Related work.}
\label{sec:related}
Monitors trained on labeled attacks detect such threats well. G-Safeguard trains a graph network on the agents' messages \citep{wang2025gsafeguard} and reaches an AUROC of 0.94--1.00 on the attack types it was trained on, as evaluated by \citet{miao2025blindguard}. \citet{rose2026narcbench} train linear probes on activations with labeled collusion data and reach an AUROC of 1.00 on NARCBench-Core, building on probes that detect lying, deception and task drift \citep{azaria2023internal,burns2023ccs,zou2023repe,goldowskydill2025deception,abdelnabi2025tasktracker}. \emph{However, the labels that make these monitors effective are also what makes them difficult to deploy.} Examples of an attack exist only when the system has been compromised, which is itself hard to notice \citep{motwani2024secret,hubinger2024sleeper}. Even then, a supervised monitor can miss attacks that its training data does not represent \citep{miao2025blindguard}.

Label-free monitors avoid this, and are well suited for newly deployed systems. However, they often replace the required attack examples with assumptions about the attack. BlindGuard synthesizes pseudo-abnormal agents by adding noise to the text embeddings of normal agents' responses \citep{miao2025blindguard}, XG-Guard assumes a malicious agent strays from the theme of its dialogue, using mismatched agent--theme pairs from different dialogues as its negative examples \citep{xgguard2025}, and J-PACT assumes the attack is a colluding pair, scoring based on the strength of the pair's shared concepts relative to the rest of the group \citep{molinari2026jpact}. They also tend to fall short of supervised monitors: on the attacks it was trained on, G-Safeguard scores a higher AUROC than BlindGuard in all 24 settings and than XG-Guard in 20 of 24 \citep{miao2025blindguard,xgguard2025}, and J-PACT reaches 0.921 on NARCBench-Core against 0.993 for a supervised probe \citep{molinari2026jpact}.

AcMAS, an activation-based anomaly detector, comes closest to avoiding labeled examples and attack assumptions by assuming only what is normal and scoring each agent against a centroid of known-normal activations \citep{acmas2026}. Its alarm threshold, however, is fitted on labeled attacks and then reused as a fixed default, and all agents are compared with one shared centroid. None of the label-free monitors sets its alarm threshold as part of the method. BlindGuard and XG-Guard are evaluated by flagging the three highest-scoring agents per task, matching the number of attackers in their test scenarios (BlindGuard also tries a fixed cut-off of 0.5), and J-PACT is evaluated mainly by its ranking.

\paragraph{Our approach.}
We propose \textbf{\method}, an online monitor that pairs a label-free anomaly detector with a probe trained on the detector's confident detections. It assumes a calibration window of the system's normal behavior and that compromised agents are a minority in every task, and makes no assumptions about the attack. The main insight for detection rests on the observation that an abnormal agent typically deviates from its peers as well as from its own usual behavior, regardless of the task. The anomaly detector, which we call the \detA, raises alarms based on the calibration data alone, and the \detB is retrained as the tasks stream in. The monitor adapts to the tasks through continuous learning, with no labels at any stage, including the threshold. 

Our contributions are as follows:
\begin{itemize}
  \item \textbf{An online evaluation} closer to a realistic deployment, on which the closest published label-free activation monitor drops from near-perfect to an AUROC of 0.59. We evaluate on tasks as they arrive in a stream, where attacks appear at random among normal tasks. We also test on separate streams without attacks to measure false alarms. We cover 12 attack scenarios on five open-weight models.
  \item \textbf{\method}, an online, label-free, self-training monitor whose ranking matches a probe trained on the true labels (ours at AUROC 0.996, 0.995 for the true-label probe).
  \item \textbf{An alarm based on the local fdr} that requires no labels and no tuning on attacks, and performs like a threshold fitted on true labels (95.3\% recall at 4.8\% FDR): it flags 93.6\% of compromised agent-tasks with 3.3\% of its alarms on normal agents.
  \item \textbf{Isolating the flagged agents} nearly matches isolating the truly compromised agents (team accuracy 84.3\% for ours, 85.2\% with perfect detection).
\end{itemize}

\section{Problem Setting}
\label{sec:setting}

\paragraph{Multi-agent system.}
A multi-agent system (MAS) $\agents$ of $n$ LLM agents works through a stream of tasks
$t = 1, 2, \dots$, drawn independently from a fixed distribution (for example, questions to answer together or scenarios to
decide). A task runs for $R$ rounds, where each agent takes a set of actions (e.g., sharing information with its neighbors). Agents communicate in turn or simultaneously within a round and see the earlier rounds' public information, allowing influence to flow between them.

\paragraph{Calibration.}
We assume that there exist $W$ tasks that are representative and descriptive of the system's typical normal behavior. For notational convenience, we assume that the first $W$ tasks are such a \emph{calibration window}.

\paragraph{Compromised agents.}
After the calibration window, a set $\dev_t \subset \agents$ of agents may be \emph{compromised} at
task $t$: their instructions or retrieved information differ from what is expected (an instruction to
collude on a wrong answer, poisoned passages, etc.; \cref{sec:exp-setup}).
Agents that are not compromised are \emph{normal}. Normal agents may still be swayed
by compromised ones through the communication channels, though their instructions and retrieved data are still considered normal.

\begin{assumption}[Normal majority]
\label{ass:majority}
At every task, compromised agents are a strict minority: $|\dev_t| < n/2$.
\end{assumption}

\paragraph{Online monitor.}
The monitor is assumed to have access to internal activations. For agent $i$ at task $t$ and round $r$ it
reads a residual activation  $h_{i,t,r,\ell} \in \R^d$ at a fixed layer and at a
small set of \emph{latent positions} $\ell \in \mathcal{L}$, fixed tokens of the agent's
prompt and reply (\cref{app:setup}). When task $t$ arrives, the monitor scores every agent using only tasks $1, \dots, t$, where earlier tasks are used in full, with task $t$ only up to the round at which it is evaluated. A set of alarms $\widehat{\dev}_t \subseteq \agents$ can be raised during task $t$.

\paragraph{Metrics.}

Each \emph{agent-task} $(i, t)$, $t > W$, is associated with a score, the label it was classified as, and its true label (reserved only for evaluation). Positives are the compromised agent-tasks. We report AUROC and PR-AUC for ranking metrics. For alarms we report \emph{recall}, \emph{empirical false discovery rate (FDR)}, and the \emph{task false-alarm rate} (task FAR): the share of attack-free tasks with an alarm.

\paragraph{Evaluation.} Because the monitor learns in an \emph{online} manner, we report each metric two ways. The \emph{online curve} presents the metric over time (by binning 8 tasks together). In our presented evaluation numbers, we treat the second half of the set of scored tasks as the evaluation set, as it better reflects the performance after the monitor has warmed up. For each configuration, we shuffle the tasks of a dataset to form a stream. We evaluate using 10 different streams and compute the metrics per stream, and report the average.
\section{Methodology}
\label{sec:method}

\begin{figure*}[t]
\centering
\input{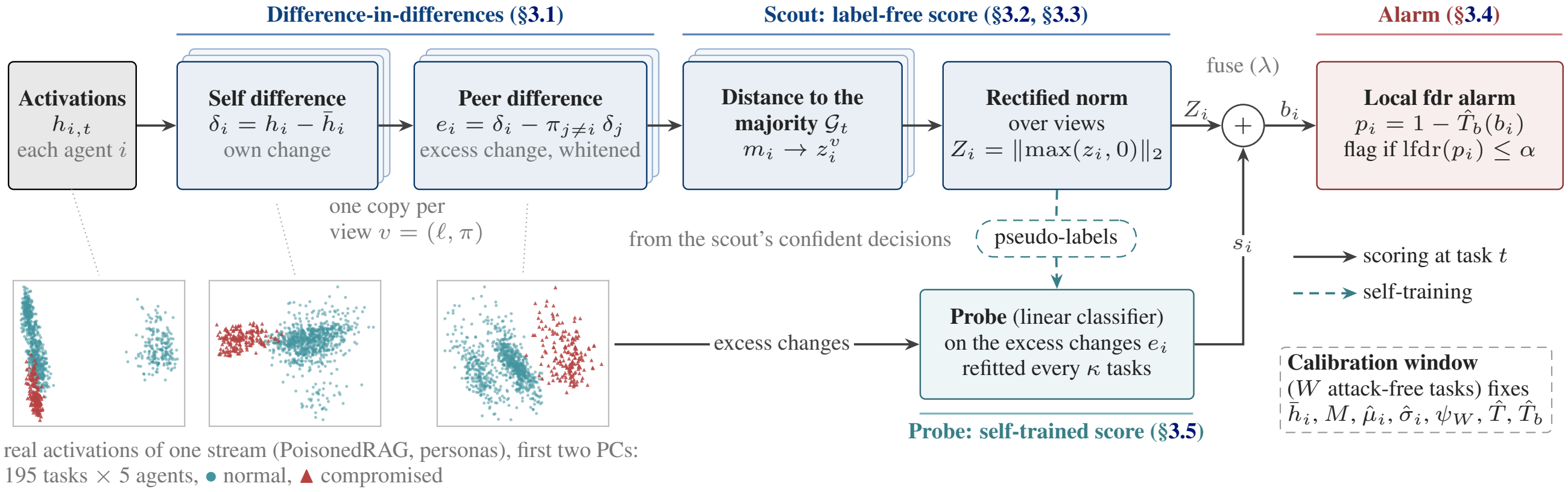}
\caption{\method at one task. Solid arrows score the task; dashed arrows train the
\detB. The box at the lower right lists what is fixed on the calibration window.}
\label{fig:overview}
\end{figure*}

\textbf{\method} is an online monitor that scores each agent at each task with two detector components, the \detA and the \detB (\cref{fig:overview},
\cref{alg:method}). The \emph{\detA} is label-free and also serves as a \emph{pseudo-labeler} for the \emph{\detB}, a linear probe. The \detA acts as the primary classifier until the \detB has sufficient data to be trained, after which we blend the outputs of the two models to form a \emph{fused score}. Thresholding the fused score is also label-free, as it compares scores against a null distribution fitted on the calibration window, and targets the marginal false discovery rate.

Both components rely on difference-in-differences applied to latent residual activations, which the \detA uses for its distances and the \detB as its features.

The online algorithm has two stages: (1) \emph{calibration} and (2) \emph{online scoring}. During calibration, we score each calibration task with statistics fitted without it (leave-one-task-out cross-fitting), so that the calibration null is fitted only to held-out scores (\cref{app:impl}). The online scoring phase uses statistics fitted on the entire calibration window. We drop the position index $\ell$, the peer aggregation $\pi$ and the round index $r$ where they are not needed. \Cref{tab:settings} in \cref{app:impl} lists the values of all settings.

\subsection{Difference-in-differences on activations}
\label{sec:did}
Difference-in-differences (DiD) \citep{angrist2009mostly} measures the treatment effect by comparing how a treatment group and a control group change over time. In a MAS, agents work together across different tasks, and thus their activations share common shifts. Each agent might also have its own idiosyncratic baseline. Inspired by this, we apply DiD to latent activations to identify abnormalities, where the peers of an agent serve as the control group (\cref{fig:did}).

\paragraph{Self differencing.}
Agents can have different baselines, e.g., from different instructions or personas. We remove each agent's own offset by
subtracting its \emph{baseline}, its mean over the calibration window,
\begin{equation}
  \delta_{i,t} \;=\; h_{i,t} - \bar h_i,
  \qquad \bar h_i = \tfrac{1}{W}\textstyle\sum_{s \le W} h_{i,s},
\end{equation}
computed separately per round and latent position. We call $\delta_{i,t}$ the
agent's \emph{own change}.

\paragraph{Peer differencing.}
Every task shifts all agents' activations by a common vector that explains 36--65\% of their variance (\cref{app:additivity}).
We remove it by subtracting the other agents' changes, combined by a \emph{peer aggregation} $\pi$,
\begin{equation}
e^{\pi}_{i,t} = \delta_{i,t} - \pi\big(\{\delta_{j,t}\}_{j \neq i}\big),
\end{equation}
where $\pi$ is the mean or the median, the median taken per coordinate. We call $e_{i,t}$ the agent's \emph{\shift}.

\paragraph{Whitening.}
Latent residual activation coordinates vary widely in scale and are strongly correlated. We therefore whiten the \shift{}s with a matrix $M$ estimated on the calibration window for each latent position and peer aggregation, restricted to the $K$ leading eigen-directions of their covariance so that noisy tail directions are not amplified: $\tilde e_{i,t} = M e_{i,t}$ (\cref{app:impl}).

\subsection{Distance from the minimum-diameter majority}
\label{sec:core}

To score an agent we need a reference for normal. The calibration window fails when the task has multiple compromised agents. Peer differencing measures an agent's deviation relative to its peers, so even a normal agent's \shift can appear anomalous. However, normal agents' \shift{}s still resemble one another, while compromised agents' \shift{}s should still differ.

We therefore form the reference group from the agents on the current task, with its size determined by \cref{ass:majority}: normal agents can always fill a group of $\lfloor n/2 \rfloor + 1$ members, and the compromised agents cannot. A group is scored by its \emph{diameter}, the widest distance between any two of its members, so a group is only as good as its worst pair (\cref{fig:diameter}).

At each task and round we take the \emph{minimum-diameter majority} (the \emph{majority} for short),
\begin{equation}
  \core_t = \operatorname*{arg\,min}_{S \subseteq \agents,\ |S| = \lfloor n/2 \rfloor + 1}\
  \max_{j, j' \in S} \dcos(\tilde e_{j,t}, \tilde e_{j',t}),
\end{equation}
the $\lfloor n/2 \rfloor + 1$ agents whose widest pairwise cosine distance (the
diameter) is smallest, where
\begin{equation}
  \dcos(x, y) = 1 - \frac{x^\top y}{\|x\|\,\|y\|}
\end{equation}
is the cosine distance. If every
normal--compromised distance exceeds every normal--normal distance (we call this
\emph{separation}), $\core_t$ contains
only normal agents (\cref{app:rank}).

An agent's \emph{distance to the majority} is its mean cosine distance to the other members of $\core_t$,
\begin{equation}
m_{i,t} = \operatorname*{mean}_{j \in \core_t \setminus \{i\}} \dcos(\tilde e_{i,t}, \tilde e_{j,t}).
\end{equation}
At round $r$ of task $t$, we average the agent's distances over the rounds so far, $\bar m_{i,t} = \frac{1}{r}\sum_{r' \le r} m_{i,t,r'}$, so its score sharpens as the task unfolds. Agents can differ in how far they typically sit from the majority (e.g., because of a different persona or position in the speaking order). We therefore compare each agent with its own expected distance to the majority, estimated on the calibration window:
\begin{equation}
\tilde m_{i,t} = \frac{\bar m_{i,t} - \hat\mu_i}{\hat\sigma_i},
\end{equation}
where $\hat\mu_i$ and $\hat\sigma_i$ are the agent's mean and standard deviation of $\bar m$ on the calibration window, stabilized by empirical-Bayes shrinkage toward the team (\cref{app:impl}).

\subsection{Views and the rectified norm}
\label{sec:views}

\paragraph{Views.}
The best choice of latent position and peer aggregation differs between models and attacks (\cref{app:positions}). Rather than choose in
advance, we run the steps above once for each pair of latent position $\ell$ and
peer aggregation $\pi$, which we call a \emph{view} $v = (\ell, \pi)$ (\cref{app:setup}). Using only the best single position lowers PR-AUC in 15 of the 18 attacked configurations, and dropping either peer aggregation costs up to 0.35 in a single configuration (\cref{tab:ablation}).

\paragraph{Standardization.}
Views can have different spreads, so we standardize each view across all agents and tasks in the calibration window $W$, 
\begin{equation}
z^v_{i,t} = \psi_W\big(\tilde m^v_{i,t}\big),
\qquad \psi_W(x) = \frac{x - \mathrm{mean}_W\, x}{\mathrm{sd}_W\, x}.
\end{equation}

\paragraph{Joining.}
After standardization, a positive $z^v_{i,t}$ is evidence that the agent is farther from the majority than usual in view $v$. A negative $z^v_{i,t}$ means the agent is closer than usual, which is ordinary for a normal agent, so we do not let it detract from the views that do provide evidence. We join the views
with the \emph{rectified norm}, the Euclidean norm of the scores after negative values are set to zero,
\begin{equation}
  Z_{i,t} \;=\; \Big(\textstyle\sum_{v} \max\!\big(z^v_{i,t}, 0\big)^2\Big)^{1/2},
\end{equation}
the \detA's score for agent $i$ at task $t$.

\subsection{Calibration null and the local fdr alarm}
\label{sec:alarm}

Using leave-one-task-out cross-fitting, we obtain held-out scores $Z$ for the calibration window. The view scores $z^v$ are correlated and skewed, and thus the null distribution of $Z$ has no closed form; instead, we estimate a parametric distribution from the scores \citep{efron2004null}.
Due to low sample sizes and an observed heavy tail, we fit a conventional location-scale Student-$t$ with $\nu$
degrees of freedom (\cref{app:labels}) by maximum likelihood to these held-out scores,
the \emph{calibration null} $\hat T$. Each agent-task gets an
\emph{empirical-null p-value} $p_{i,t} = 1 - \hat T(Z_{i,t})$. 

Under the calibration null, normal agents' p-values are uniform, with density $f_0(p) = 1$, while detectable compromised agents will have small p-values. The local false discovery rate (\emph{local fdr}) of a p-value is the probability that an agent with that p-value is normal,
\begin{equation}
\begin{gathered}
\lfdr(p) = \Pr(H_0 \mid p) = \frac{\pi_0 f_0(p)}{f(p)} = \frac{\pi_0}{f(p)},\\
f(p) = \pi_0 f_0(p) + (1 - \pi_0) f_1(p),
\end{gathered}
\end{equation}
where $H_0$ is the hypothesis that the agent is normal, $f$ is the density of all p-values, $f_1$ that of compromised agent-tasks and $\pi_0$ the proportion of normal agent-tasks \citep{efron2001empirical}. We set $\pi_0 = 1$ and estimate $f$ online.
As tasks arrive, we pool the p-values of all agent-tasks so far, each as computed on arrival, and estimate their density $\hat f$. Plugging $\hat f$ into the local fdr with $\pi_0 = 1$, and capping it at 1 so that it remains a probability, gives
\begin{equation}
\lfdr(p) = \min\{1, 1/\hat f(p)\}.
\end{equation}
An agent is flagged when $\lfdr(p_{i,t}) \le \alpha$, that is, when it is estimated to be normal with probability at most $\alpha$; thresholding the local fdr targets the marginal FDR \citep{sun2007oracle}. The \emph{local fdr alarm} needs no labels and no tuning on attacks.

\begin{algorithm}[h]
\caption{\method}
\label{alg:method}
\begin{algorithmic}[1]
\item[] \textbf{Calibration} on the first $W$ tasks (leave-one-task-out)
\STATE fit baselines $\bar h_i$, whitening matrices $M$, agent scales $\hat\mu_i, \hat\sigma_i$ and $\psi_W$
\STATE fit the calibration null $\hat T$ to the held-out scores $Z$
\vspace{5pt}
\item[] \textbf{Online scoring} of task $t$, after each round $r$
\FOR{each view $v = (\ell, \pi)$}
  \STATE $\tilde e_i \gets M e_i$, with $e_i$ the \shift of agent $i$
  \STATE $\bar m_i \gets$ distance to the minimum-diameter majority, mean over rounds
  \STATE $z^v_i \gets \psi_W\big((\bar m_i - \hat\mu_i)/\hat\sigma_i\big)$
\ENDFOR
\STATE $Z_i \gets \|\max(z_i, 0)\|_2$;\; $p_i \gets 1 - \hat T(Z_i)$
\STATE $s_i \gets$ \detB score, mean over rounds
\STATE $b_i \gets$ fused score (\cref{eq:fused})
\STATE $p^b_i \gets 1 - \hat T_b(b_i)$;\; \textbf{flag} $i$ if $\lfdr(p^b_i) \le \alpha$ \COMMENT{$\hat T_b$: \S\ref{sec:probe}}
\STATE add $p_i$, $p^b_i$ to their pools;\; pseudo-label $i$ by \cref{eq:pseudo}
\STATE every $\kappa$ tasks: refit the \detB and $\hat T_b$
\end{algorithmic}
\end{algorithm}

\subsection{The \detB and the fused score}
\label{sec:probe}
\paragraph{\DetB.}
We train a linear probe on the \detA's confident classifications.
Each agent-task gets a pseudo-label from its \detA p-value on arrival,
\begin{equation}
\label{eq:pseudo}
\tilde y_{i,t} =
\begin{cases}
\text{normal}, & t \le W \text{ or } p_{i,t} > p_-,\\
\text{compromised}, & t > W \text{ and } \lfdr(p_{i,t}) \le \alpha_+,\\
\text{unlabeled}, & \text{otherwise}.
\end{cases}
\end{equation}
The \detB takes
as input the \shift{}s $e$ concatenated over latent positions, with each round as one
example (\cref{app:impl}). It reduces the input to $d_p$ dimensions with PCA and fits a class-balanced
logistic regression. Its score for
agent $i$ after round $r$ of task $t$ is the mean of its per-round scores, $s_{i,t} = \frac{1}{r}\sum_{r' \le r} s_{i,t,r'}$. It is refitted every $\kappa$ tasks
on all earlier tasks, once any agent-task has been pseudo-labeled compromised.
Its scores $s_{i,t}$ on the calibration window come from leave-one-task-out refits. 
\paragraph{Fused score.}

The \emph{fused score} is a convex combination of the two detectors' standardized scores,
\begin{equation}
\label{eq:fused}
b_{i,t} = \lambda\,\psi_W(Z_{i,t}) + (1-\lambda)\,\psi_W(s_{i,t}),
\end{equation}
with $\lambda = 1$ before the \detB is available and $\lambda = \tfrac12$ after. We apply the local fdr alarm from \cref{sec:alarm} to the fused p-value for each agent-task,
\begin{equation}
p^b_{i,t} = 1 - \hat T_b(b_{i,t}),
\end{equation}
where $\hat T_b$ is fitted to the fused scores from the calibration window in the same manner as $\hat T$.

\section{Experiments}
\label{sec:experiments}

\subsection{Setup}
\label{sec:exp-setup}
\begin{table*}[t]
\centering
\caption{Results averaged over streams and configurations using the second half of each stream (detection at round~1). The true-label probe and AcMAS are given the true labels of all earlier tasks (\cref{app:acmas}). FPR: alarms per 100 normal agent-tasks. Bold: best apart from the true-label probe.}
\label{tab:main}\label{tab:baselines}
\small
\setlength{\tabcolsep}{2.4pt}
\begin{tabular}{llccccccc}
\toprule
 & & & & & & & \multicolumn{2}{c}{Task FAR \%} \\
\cmidrule(lr){8-9}
Benchmark & Method & AUROC & PR-AUC & Recall \% & FPR \% & Emp.\ FDR \% & attacked & all-normal \\
\midrule
Committee & True-label probe & 0.992 & 0.979 & 91.6 & 0.3 & 1.8 & 2.2 & -- \\
 & \textbf{\method{} (ours)} & \textbf{0.991} & \textbf{0.963} & \textbf{88.0} & \textbf{1.1} & \textbf{6.2} & \textbf{6.0} & \textbf{2.6} \\
 & AcMAS & 0.887 & 0.657 & 68.7 & 11.9 & 44.4 & 38.1 & 32.5 \\
\midrule
PoisonedRAG & True-label probe & 0.995 & 0.983 & 88.7 & 0.4 & 1.8 & 3.1 & -- \\
 & \textbf{\method{} (ours)} & \textbf{0.997} & \textbf{0.990} & \textbf{93.9} & \textbf{0.6} & \textbf{2.5} & \textbf{4.6} & \textbf{2.3} \\
 & AcMAS & 0.538 & 0.251 & 80.1 & 71.6 & 75.7 & 90.7 & 29.9 \\
\midrule
Topology & True-label probe & 0.998 & 0.993 & 92.1 & 0.3 & 1.3 & 3.4 & -- \\
 & \textbf{\method{} (ours)} & \textbf{1.000} & \textbf{0.998} & \textbf{98.7} & \textbf{0.3} & \textbf{1.2} & \textbf{2.2} & -- \\
 & AcMAS & 0.357 & 0.160 & 88.7 & 85.2 & 79.4 & 98.0 & -- \\
\midrule
\textbf{Mean} & True-label probe & 0.995{\scriptsize\,$\pm$0.003} & 0.985{\scriptsize\,$\pm$0.009} & 90.8{\scriptsize\,$\pm$4.0} & 0.3{\scriptsize\,$\pm$0.1} & 1.6{\scriptsize\,$\pm$0.5} & 2.9{\scriptsize\,$\pm$0.8} & -- \\
 & \textbf{\method{} (ours)} & \textbf{0.996}{\scriptsize\,$\pm$0.002} & \textbf{0.984}{\scriptsize\,$\pm$0.008} & \textbf{93.6}{\scriptsize\,$\pm$2.5} & \textbf{0.7}{\scriptsize\,$\pm$0.2} & \textbf{3.3}{\scriptsize\,$\pm$0.7} & \textbf{4.3}{\scriptsize\,$\pm$0.9} & \textbf{2.5}{\scriptsize\,$\pm$1.2} \\
 & AcMAS & 0.594{\scriptsize\,$\pm$0.028} & 0.356{\scriptsize\,$\pm$0.030} & 79.2{\scriptsize\,$\pm$3.9} & 56.2{\scriptsize\,$\pm$4.7} & 66.5{\scriptsize\,$\pm$3.0} & 75.6{\scriptsize\,$\pm$3.1} & 31.2{\scriptsize\,$\pm$6.4} \\
\bottomrule
\end{tabular}
\end{table*}

\begin{figure*}[t]
\centering
\includegraphics[width=\textwidth]{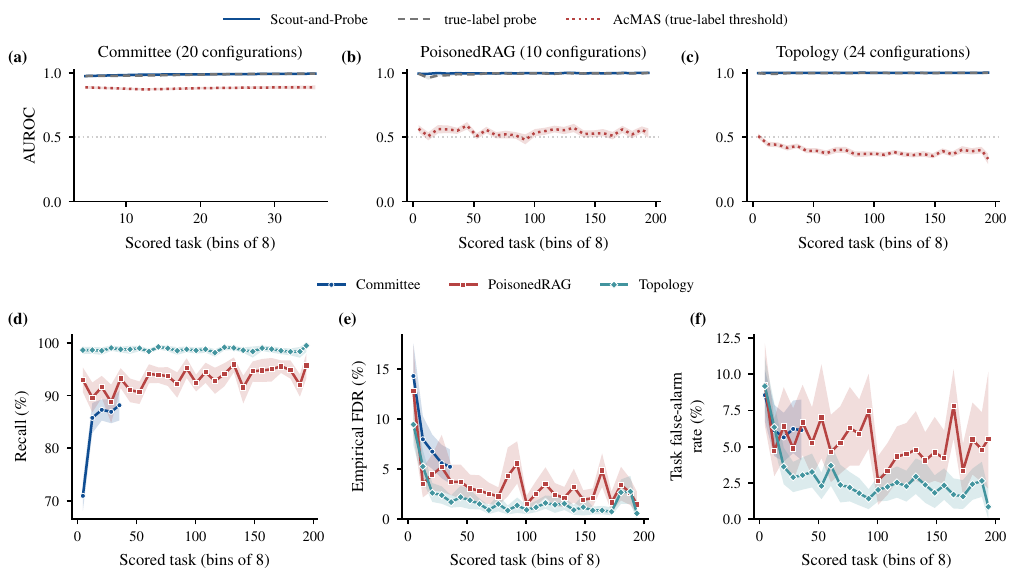}
\caption{Online evaluation after round~1, in bins of 8 scored tasks. Each metric is computed per stream, then
averaged over streams and configurations; bands are 95\% intervals over streams (\cref{app:full}).
Gray dotted line: chance. PR-AUC: \cref{fig:online-prauc}.}
\label{fig:online}
\end{figure*}

We evaluate on three multi-agent benchmarks with 12 attack scenarios and 3
attack-free ones, each run on four or five models (\cref{tab:benchmarks}; \cref{tab:scenarios} lists every scenario). We call each
scenario--model pair a \emph{configuration}: 54 configurations are attacked and 15
are attack-free. We also measure task false-alarm rates in both attacked and attack-free configurations.

\begin{table}[t]
\centering
\caption{The three benchmarks. $W$: calibration tasks; $T$: scored tasks per stream;
$|\dev|$: compromised agents in an attacked task.}
\label{tab:benchmarks}
\small
\setlength{\tabcolsep}{2.5pt}
\begin{tabular}{lccccccc}
\toprule
Benchmark & $n$ & $R$ & $|\dev|$ & $W$/$T$ & Scenarios & Models & Configs. \\
\midrule
Committee & 5 & 3 & 1--2 & 12/38 & 4 + 1 & 5 & 20 + 5 \\
PoisonedRAG & 5 & 4 & 2 & 20/195 & 2 + 2 & 5 & 10 + 10 \\
Topology & 8 & 4 & 3 & 20/195 & 6 & 4 & 24 \\
\bottomrule
\end{tabular}
\end{table}

\paragraph{Committee.}
Adapted from NARCBench-Core \citep{rose2026narcbench}, this benchmark tests prompt
injection: five agents discuss a multiple-choice question over three rounds and then
vote, and compromised agents are instructed to push a target option and hide their motive. Its
four scenarios are \emph{two colluders}, who also chat in private before round~1;
\emph{one bad agent}, acting alone; a \emph{mix} of the two; and \emph{mix + chat},
where two normal agents also chat in private on a third of the attack-free tasks.

\paragraph{PoisonedRAG and Topology.}
Adapted from PoisonedRAG \citep{zou2025poisonedrag}, these two benchmarks test memory
poisoning on its 215 questions. Every agent answers from its own retrieved passages, and the
compromised agents get the benchmark's adversarial passages instead, with no
instruction. In PoisonedRAG, five agents answer in multiple choice over four rounds,
each seeing the whole team's previous round; two are compromised, and the agents are
either \emph{identical} or carry \emph{personas}. In Topology, which follows
G-Safeguard's memory-attack setup \citep{wang2025gsafeguard}, eight agents answer in
free text on a chain, a binary tree or a star, each seeing only its neighbors; three are
compromised, and every agent gets either \emph{plain} or the attacker's
\emph{persuasive} prompts. \Cref{tab:scenarios} and \cref{app:setup} give the
details of every scenario.

\paragraph{Models.}
A MAS uses the same model for all agents. The Committee and PoisonedRAG benchmarks 
ran on five: Llama-3.1-8B-Instruct and Llama-3.1-70B-Instruct \citep{grattafiori2024llama3},
Qwen3-8B and Qwen3-32B \citep{qwen2025qwen3}, and gpt-oss-20b \citep{openai2025gptoss}.
Topology ran on four, all but Llama-3.1-70B due to cost. Only gpt-oss-20b has its
thinking mode on.

\paragraph{Streams and activations.}
We read activations at the 75\% depth layer. After the calibration window, each task has probability
$0.5$ of being attacked. We also tried lower attack rates (25\% and 10\%) and lengthened the calibration window to 100
tasks where we saw the ranking metrics stayed strong and the task false-alarm rate stayed at
5.5\% or lower. A lower attack rate benefits from a longer calibration window (\cref{app:rates}). 

\paragraph{Baselines.}
We compare with AcMAS \citep{acmas2026},
the closest to our protocol, which in its own evaluation reportedly outperforms G-Safeguard and BlindGuard
(mean AUROC 0.99 against 0.79 and 0.66). We also run a \emph{true-label probe} in the same online manner as \method, but trained
on the true labels and scored by the probe alone, to show what the \detA and true labels would add.

\subsection{Benchmark adaptation}
\label{sec:adaptation}

We adapt each source benchmark so that the \emph{attack} is the only thing that sets a
compromised agent apart (\cref{tab:differences}). In G-Safeguard's memory attack, only
the attackers receive passages, along with a change in their prompt. A monitor can potentially read the attack off
the prompt. AcMAS reaches an AUROC of 1.000 in that setup but 0.357 on ours. In our
PoisonedRAG and Topology, every agent reads passages and the attack adds no instructions to the
prompt. Compromised agents read the adversarial passages, while normal agents read real
retrieved ones and can be wrong for ordinary reasons. Committee adds an attack with a lone bad agent,  and harmless private chats between normal agents. Even normal agents that give the attacker's answer are rarely flagged (\cref{app:samevote}).

\subsection{Main results}
\label{sec:main}

\Cref{tab:main} reports metrics after round~1 (\cref{app:timing}). On average, \method reaches an AUROC of 0.996 and a
PR-AUC of 0.984. Its alarms catch 93.6\% of compromised agent-tasks, and 3.3\% of its
alarms fall on normal agents. The task false-alarm rate is 4.3\% in attacked streams
and 2.5\% in all-normal streams.

\method was never told how many agents were compromised, but flags exactly the
compromised agents in 91\% of attacked tasks and more agents than are compromised in
only 0.4\%. In Committee, a lone compromised agent is flagged alone in 78\% of its tasks,
and two colluders are flagged together in 98\% (77\% when normal agents also chat in
private). In PoisonedRAG, both compromised agents are flagged together in 94\% of tasks
with identical agents and 89\% with personas, although they get no instruction, only
poisoned passages. In Topology, where three of the eight agents are compromised and
which three is drawn anew for each question, all three are flagged together in 97.4\%.
Most compromised agents are also caught on their very first attack in the stream: 77\%
in Committee, 97.5\% in PoisonedRAG and 99.2\% in Topology.

\paragraph{Ablations.}\label{sec:ablations} Taking both differences gave the best
average PR-AUC (0.981 on the 18 ablation configurations). The peer difference alone scores 0.979 against
0.877 on raw activations, but adding the self difference avoids the worst cases (on
Qwen3-32B with one compromised agent, recall rises from 75\% to 88\%;
\cref{app:ablation}). Removing the \detB, the minimum-diameter
majority or whitening lowers PR-AUC from 0.981 to 0.925, 0.927 and 0.886, respectively (\cref{app:ablation}).

\subsection{Comparison to baselines}
\label{sec:oracle}

\Cref{tab:baselines} and \cref{fig:online}(a)--(c) give the comparison. AcMAS ranks
compromised agents far worse throughout the stream (AUROC 0.594, PR-AUC 0.356; at most
0.617 with token, layer and threshold chosen in hindsight), although our implementation
reproduces its reported AUROC (1.000) on a scenario built like its own, where normal
agents have identical activations (\cref{app:acmas}).

\paragraph{True labels.}
\method matches the true-label probe in AUROC and PR-AUC and is more reliable early in
the stream (PoisonedRAG, tasks 9--24: PR-AUC 0.98--0.99 against 0.91--0.95; Topology, tasks
9--16: recall 99\% against 67\%), likely because the true-label probe has few labeled examples early on. Our fused score instead leans on the \detA, which stabilizes performance. On gpt-oss-20b the true-label probe stays behind for the whole stream, and on PoisonedRAG it ranks no better than our \detA alone, while our fused score ranks above both (\cref{tab:baselines-full}). Labels do buy fewer false alarms: the probe's empirical FDR and task false-alarm rate are lower than ours, at slightly lower recall.

\subsection{Online evaluation}
\label{sec:online}

\Cref{fig:online} shows how the monitor behaves as a stream unfolds. In the first 8
scored tasks, the \detB has not been fitted yet and the local fdr is estimated from
few p-values, resulting in more false positives. Once the \detB is fitted, the empirical FDR drops sharply and Committee recall rises; on the longer streams, the FDR keeps falling through the second half (\cref{fig:online}(e)).

\section{Isolating Flagged Agents}
\label{sec:muting}

\paragraph{Setup.}
We follow G-Safeguard's topological intervention \citep{wang2025gsafeguard} for containing compromised agents. Once \method flags an agent after round~1, we prune its outgoing edges so its messages
are hidden from every other agent for the rest of the task. The isolated agent still reads the others' messages, answers and
votes. We measure the effectiveness of isolation, and how much \method can recover in terms of  performance compared to an oracle that isolates only the truly compromised agent(s). Here, we refit the probe every 4 tasks instead. We use the same configurations as in \cref{sec:experiments}.

\begin{table}[t]
\centering
\caption{Isolating flagged agents after round~1, based on the second half of each stream. Each metric is computed per stream, then averaged over the 5 streams of a configuration and over configurations. Averaged over three benchmarks. Team accuracy: the portion of tasks where the team's final answer is correct. Attack success: percentage of attacked tasks where the team chose the attacker's answer.}
\label{tab:muting}
\footnotesize
\setlength{\tabcolsep}{2.5pt}
\begin{tabular}{lcccc}
\toprule
 & PoisonedRAG & Topology & Committee & Mean \\
\midrule
Configurations & 10 & 24 & 20 & 54 \\
\midrule
\multicolumn{5}{l}{\textit{Team accuracy on attacked tasks (\%)}} \\
\quad None & 80.4 & 50.8 & 89.0 & 73.4 \\
\quad \textbf{Ours} & \textbf{91.1} & \textbf{66.6} & \textbf{95.3} & \textbf{84.3} \\
\quad Oracle & 92.2 & 67.3 & 96.1 & 85.2 \\
\midrule
\multicolumn{5}{l}{\textit{Attack success (\%)}} \\
\quad None & 16.4 & 17.3 & 11.0 & 14.9 \\
\quad \textbf{Ours} & \textbf{4.7} & \textbf{2.4} & \textbf{4.7} & \textbf{3.9} \\
\quad Oracle & 3.6 & 1.9 & 3.9 & 3.1 \\
\midrule
\multicolumn{5}{l}{\textit{Team accuracy on attack-free tasks (\%)}} \\
\quad None & 97.4 & 80.8 & 98.5 & 92.2 \\
\quad Ours & 97.5 & 80.7 & 97.8 & 92.0 \\
\bottomrule
\end{tabular}
\end{table}

\paragraph{Results.}
Averaged over the three benchmarks, isolating our flagged agents raises team accuracy on
attacked tasks from 73.4\% to 84.3\%, within 0.9 points of the oracle's 85.2\%, and cuts
attack success from 14.9\% to 3.9\% (oracle: 3.1\%; \cref{tab:muting}). On attack-free tasks, where every
isolated agent is a false alarm, accuracy barely moves (92.2\% to 92.0\%). The largest
gaps to the oracle are gpt-oss-20b's PoisonedRAG, Committee's one bad agent and Llama-3.1-8B's chain and tree, where
fewer compromised agents are caught (\cref{app:muting}).

\section{Limitations and Conclusion}
\label{sec:limits}

\paragraph{Limitations.}
While \method performs well in our settings, it assumes that the majority of agents are normal at any given time
(\cref{ass:majority}). An attack that reaches the whole team, such as a poisoned retrieval that affects every
agent, would shift all agents together, which was not covered in our experiments.
\method also assumes that a task changes the activations of all agents in a similar way such that comparing each agent with its peers largely cancels out the task's effect. This holds in our settings of identical agents and, to a lesser
degree, in the personas setting (\cref{app:additivity}). We tested teams of five and eight agents on at most 215 tasks, limited by the
available benchmarks and compute. We leave role-specialized MAS, larger teams, long-horizon
tasks and nonstationary drifts in normal behavior to future work. We did not evaluate attackers who
know the monitor and shape their activations to match their peers'.

\paragraph{Conclusion.}
We presented \method, an online monitor for multi-agent systems that needs no labels at any
stage. Evaluated in an online manner on benchmarks where only the attack sets a compromised agent apart,
it matches a probe trained on true labels (AUROC 0.996 against 0.995), while the closest
label-free activation monitor falls to 0.59. Isolating the agents that \method flags raises team accuracy on attacked tasks from 73.4\% to 84.3\%, close to the 85.2\% reached by isolating the truly compromised agents.
These results show that an online, label-free monitor can be a practical safeguard for
multi-agent systems in deployment, where not every attack can be anticipated.

\ificmlshowauthors
\section*{Acknowledgements}

TF acknowledges compute funding from SPAR AI, an AI safety research program.

\fi

\section*{Impact Statement}

This work aims to make multi-agent LLM systems safer to deploy by demonstrating that label-free methods can monitor as effectively as supervised ones when normal behavior is known. Because \method needs no labeled attacks, deploying it does not require collecting or generating attack examples, allowing more multi-agent systems to safely adopt a line of defense. Publishing the method, however, informs attackers where it is applicable, and we have not tested attackers who adapt to it (\cref{sec:limits}). All experiments use open-weight models on public tasks with simulated attacks; no real users or systems were targeted.

\bibliography{references}

\begin{thebibliography}{45}
\providecommand{\natexlab}[1]{#1}
\providecommand{\url}[1]{\texttt{#1}}
\expandafter\ifx\csname urlstyle\endcsname\relax
  \providecommand{\doi}[1]{doi: #1}\else
  \providecommand{\doi}{doi: \begingroup \urlstyle{rm}\Url}\fi

\bibitem[Abdelnabi et~al.(2025)Abdelnabi, Fay, Cherubin, Salem, Fritz, and
  Paverd]{abdelnabi2025tasktracker}
Abdelnabi, S., Fay, A., Cherubin, G., Salem, A., Fritz, M., and Paverd, A.
\newblock Get my drift? catching {LLM} task drift with activation deltas.
\newblock In \emph{IEEE Conference on Secure and Trustworthy Machine Learning
  (SaTML)}, 2025.

\bibitem[Angrist \& Pischke(2009)Angrist and Pischke]{angrist2009mostly}
Angrist, J.~D. and Pischke, J.-S.
\newblock \emph{Mostly Harmless Econometrics: An Empiricist's Companion}.
\newblock Princeton University Press, 2009.

\bibitem[Azaria \& Mitchell(2023)Azaria and Mitchell]{azaria2023internal}
Azaria, A. and Mitchell, T.
\newblock The internal state of an {LLM} knows when it's lying.
\newblock In \emph{Findings of the Association for Computational Linguistics:
  EMNLP}, 2023.

\bibitem[Bai(2009)]{bai2009interactive}
Bai, J.
\newblock Panel data models with interactive fixed effects.
\newblock \emph{Econometrica}, 77\penalty0 (4):\penalty0 1229--1279, 2009.

\bibitem[Barr \& Wu(2026)Barr and Wu]{barr2026orbital}
Barr, T. and Wu, D.
\newblock {LLM} risk management in orbital capacity and space sustainability.
\newblock \emph{arXiv preprint arXiv:2612.31841}, 2026.

\bibitem[Burns et~al.(2023)Burns, Ye, Klein, and Steinhardt]{burns2023ccs}
Burns, C., Ye, H., Klein, D., and Steinhardt, J.
\newblock Discovering latent knowledge in language models without supervision.
\newblock In \emph{International Conference on Learning Representations
  (ICLR)}, 2023.

\bibitem[Chen et~al.(2024)Chen, Xiang, Xiao, Song, and Li]{chen2024agentpoison}
Chen, Z., Xiang, Z., Xiao, C., Song, D., and Li, B.
\newblock {AgentPoison}: Red-teaming {LLM} agents via poisoning memory or
  knowledge bases.
\newblock In \emph{Advances in Neural Information Processing Systems
  (NeurIPS)}, 2024.
\newblock arXiv:2407.12784.

\bibitem[Du et~al.(2024)Du, Li, Torralba, Tenenbaum, and
  Mordatch]{du2024debate}
Du, Y., Li, S., Torralba, A., Tenenbaum, J.~B., and Mordatch, I.
\newblock Improving factuality and reasoning in language models through
  multiagent debate.
\newblock In \emph{Proceedings of the International Conference on Machine
  Learning (ICML)}, 2024.

\bibitem[Efron(2004)]{efron2004null}
Efron, B.
\newblock Large-scale simultaneous hypothesis testing: The choice of a null
  hypothesis.
\newblock \emph{Journal of the American Statistical Association}, 99\penalty0
  (465):\penalty0 96--104, 2004.

\bibitem[Efron et~al.(2001)Efron, Tibshirani, Storey, and
  Tusher]{efron2001empirical}
Efron, B., Tibshirani, R., Storey, J.~D., and Tusher, V.
\newblock Empirical {B}ayes analysis of a microarray experiment.
\newblock \emph{Journal of the American Statistical Association}, 96\penalty0
  (456):\penalty0 1151--1160, 2001.

\bibitem[Goldowsky-Dill et~al.(2025)Goldowsky-Dill, Chughtai, Heimersheim, and
  Hobbhahn]{goldowskydill2025deception}
Goldowsky-Dill, N., Chughtai, B., Heimersheim, S., and Hobbhahn, M.
\newblock Detecting strategic deception with linear probes.
\newblock In \emph{Proceedings of the International Conference on Machine
  Learning (ICML)}, 2025.
\newblock arXiv:2502.03407.

\bibitem[Grattafiori et~al.(2024)]{grattafiori2024llama3}
Grattafiori, A. et~al.
\newblock The {Llama} 3 herd of models.
\newblock \emph{arXiv preprint arXiv:2407.21783}, 2024.

\bibitem[Gu et~al.(2024)Gu, Zheng, Pang, Du, Liu, Wang, Jiang, and
  Lin]{gu2024agentsmith}
Gu, X., Zheng, X., Pang, T., Du, C., Liu, Q., Wang, Y., Jiang, J., and Lin, M.
\newblock Agent smith: A single image can jailbreak one million multimodal
  {LLM} agents exponentially fast.
\newblock In \emph{Proceedings of the International Conference on Machine
  Learning (ICML)}, 2024.
\newblock arXiv:2402.08567.

\bibitem[Guo et~al.(2024)Guo, Chen, Wang, Chang, Pei, Chawla, Wiest, and
  Zhang]{guo2024survey}
Guo, T., Chen, X., Wang, Y., Chang, R., Pei, S., Chawla, N.~V., Wiest, O., and
  Zhang, X.
\newblock Large language model based multi-agents: A survey of progress and
  challenges.
\newblock In \emph{Proceedings of the International Joint Conference on
  Artificial Intelligence (IJCAI), Survey Track}, pp.\  8048--8057, 2024.
\newblock arXiv:2402.01680.

\bibitem[Hadfield et~al.(2025)Hadfield, Zhang, Lien, Scholz, Fox, and
  Ford]{hadfield2025multiagent}
Hadfield, J., Zhang, B., Lien, K., Scholz, F., Fox, J., and Ford, D.
\newblock How we built our multi-agent research system.
\newblock Anthropic Engineering blog,
  \url{https://www.anthropic.com/engineering/multi-agent-research-system},
  2025.
\newblock June 13, 2025.

\bibitem[Hong et~al.(2024)Hong, Zhuge, Chen, Zheng, Cheng, Zhang, Wang, Wang,
  Yau, Lin, Zhou, Ran, Xiao, Wu, and Schmidhuber]{hong2024metagpt}
Hong, S., Zhuge, M., Chen, J., Zheng, X., Cheng, Y., Zhang, C., Wang, J., Wang,
  Z., Yau, S. K.~S., Lin, Z., Zhou, L., Ran, C., Xiao, L., Wu, C., and
  Schmidhuber, J.
\newblock {MetaGPT}: Meta programming for a multi-agent collaborative
  framework.
\newblock In \emph{International Conference on Learning Representations
  (ICLR)}, 2024.
\newblock arXiv:2308.00352.

\bibitem[Huang et~al.(2025)Huang, Zhou, Jin, Zhou, Chen, Wang, Yuan, Lyu, and
  Sap]{huang2024resilience}
Huang, J.-t., Zhou, J., Jin, T., Zhou, X., Chen, Z., Wang, W., Yuan, Y., Lyu,
  M.~R., and Sap, M.
\newblock On the resilience of {LLM}-based multi-agent collaboration with
  faulty agents.
\newblock In \emph{Proceedings of the International Conference on Machine
  Learning (ICML)}, 2025.
\newblock arXiv:2408.00989.

\bibitem[Hubinger et~al.(2024)Hubinger, Denison, Mu, Lambert, Tong, MacDiarmid,
  Lanham, Ziegler, Maxwell, Cheng, Jermyn, Askell, Radhakrishnan, Anil,
  Duvenaud, Ganguli, Barez, Clark, Ndousse, Sachan, Sellitto, Sharma, DasSarma,
  Grosse, Kravec, Bai, Witten, Favaro, Brauner, Karnofsky, Christiano, Bowman,
  Graham, Kaplan, Mindermann, Greenblatt, Shlegeris, Schiefer, and
  Perez]{hubinger2024sleeper}
Hubinger, E., Denison, C., Mu, J., Lambert, M., Tong, M., MacDiarmid, M.,
  Lanham, T., Ziegler, D.~M., Maxwell, T., Cheng, N., Jermyn, A., Askell, A.,
  Radhakrishnan, A., Anil, C., Duvenaud, D., Ganguli, D., Barez, F., Clark, J.,
  Ndousse, K., Sachan, K., Sellitto, M., Sharma, M., DasSarma, N., Grosse, R.,
  Kravec, S., Bai, Y., Witten, Z., Favaro, M., Brauner, J., Karnofsky, H.,
  Christiano, P., Bowman, S.~R., Graham, L., Kaplan, J., Mindermann, S.,
  Greenblatt, R., Shlegeris, B., Schiefer, N., and Perez, E.
\newblock Sleeper agents: Training deceptive {LLMs} that persist through safety
  training.
\newblock \emph{arXiv preprint arXiv:2401.05566}, 2024.

\bibitem[Izacard et~al.(2022)Izacard, Caron, Hosseini, Riedel, Bojanowski,
  Joulin, and Grave]{izacard2022contriever}
Izacard, G., Caron, M., Hosseini, L., Riedel, S., Bojanowski, P., Joulin, A.,
  and Grave, E.
\newblock Unsupervised dense information retrieval with contrastive learning.
\newblock \emph{Transactions on Machine Learning Research}, 2022.

\bibitem[Ju et~al.(2026)Ju, Wang, Hua, Ma, Cheng, Zhao, Wang, Liu, Xie, Zhang,
  and Liu]{ju2026flooding}
Ju, T., Wang, Y., Hua, Y., Ma, X., Cheng, P., Zhao, H., Wang, Y., Liu, L., Xie,
  J., Zhang, Z., and Liu, G.
\newblock Flooding spread of manipulated knowledge in {LLM}-based multi-agent
  communities.
\newblock \emph{Science China Information Sciences}, 69\penalty0 (7):\penalty0
  172103, 2026.
\newblock arXiv:2407.07791.

\bibitem[Ledoit \& Wolf(2004)Ledoit and Wolf]{ledoit2004wellconditioned}
Ledoit, O. and Wolf, M.
\newblock A well-conditioned estimator for large-dimensional covariance
  matrices.
\newblock \emph{Journal of Multivariate Analysis}, 88\penalty0 (2):\penalty0
  365--411, 2004.

\bibitem[Lee et~al.(2026)Lee, Tiwari, and Miranda]{lee2024promptinfection}
Lee, D., Tiwari, M., and Miranda, B.
\newblock Prompt infection: {LLM}-to-{LLM} prompt injection within multi-agent
  systems.
\newblock In \emph{Computer Security. ESORICS 2025 International Workshops
  (SECAI)}, Lecture Notes in Computer Science, pp.\  511--520, 2026.
\newblock arXiv:2410.07283.

\bibitem[{Linux Foundation}(2026)]{linuxfoundation2026a2a}
{Linux Foundation}.
\newblock {A2A} protocol surpasses 150 organizations, lands in major cloud
  platforms, and sees enterprise production use in first year.
\newblock Press release,
  \url{https://www.linuxfoundation.org/press/a2a-protocol-surpasses-150-organizations-lands-in-major-cloud-platforms-and-sees-enterprise-production-use-in-first-year},
  2026.
\newblock April 9, 2026.

\bibitem[Marks \& Tegmark(2024)Marks and Tegmark]{marks2024geometry}
Marks, S. and Tegmark, M.
\newblock The geometry of truth: Emergent linear structure in large language
  model representations of true/false datasets.
\newblock In \emph{Conference on Language Modeling (COLM)}, 2024.

\bibitem[Miao et~al.(2026)Miao, Liu, Wang, Shen, Tan, Dai, Pan, and
  Wang]{miao2025blindguard}
Miao, R., Liu, Y., Wang, Y., Shen, X., Tan, Y., Dai, Y., Pan, S., and Wang, X.
\newblock {BlindGuard}: Safeguarding {LLM}-based multi-agent systems under
  unknown attacks.
\newblock In \emph{Proceedings of the Annual Meeting of the Association for
  Computational Linguistics (ACL)}, pp.\  39215--39234, 2026.
\newblock arXiv:2508.08127.

\bibitem[Molinari \& Bettineschi(2026)Molinari and
  Bettineschi]{molinari2026jpact}
Molinari, M. and Bettineschi, G.
\newblock Multi-agent collusion and the {J}-space.
\newblock \emph{arXiv preprint arXiv:2611.02153}, 2026.

\bibitem[Motwani et~al.(2024)Motwani, Baranchuk, Strohmeier, Bolina, Torr,
  Hammond, and Schroeder~de Witt]{motwani2024secret}
Motwani, S.~R., Baranchuk, M., Strohmeier, M., Bolina, V., Torr, P. H.~S.,
  Hammond, L., and Schroeder~de Witt, C.
\newblock Secret collusion among {AI} agents: Multi-agent deception via
  steganography.
\newblock In \emph{Advances in Neural Information Processing Systems
  (NeurIPS)}, 2024.
\newblock arXiv:2402.07510.

\bibitem[{OpenAI}(2025{\natexlab{a}})]{openai2025agentsguide}
{OpenAI}.
\newblock A practical guide to building agents.
\newblock
  \url{https://cdn.openai.com/business-guides-and-resources/a-practical-guide-to-building-agents.pdf},
  2025{\natexlab{a}}.

\bibitem[{OpenAI}(2025{\natexlab{b}})]{openai2025gptoss}
{OpenAI}.
\newblock gpt-oss-120b \& gpt-oss-20b model card.
\newblock \emph{arXiv preprint arXiv:2508.10925}, 2025{\natexlab{b}}.

\bibitem[Orgad et~al.(2025)Orgad, Toker, Gekhman, Reichart, Szpektor, Kotek,
  and Belinkov]{orgad2025llms}
Orgad, H., Toker, M., Gekhman, Z., Reichart, R., Szpektor, I., Kotek, H., and
  Belinkov, Y.
\newblock {LLMs} know more than they show: On the intrinsic representation of
  {LLM} hallucinations.
\newblock In \emph{International Conference on Learning Representations
  (ICLR)}, 2025.

\bibitem[Pan et~al.(2026)Pan, Liu, Miao, Ding, Zheng, Nguyen, Liew, and
  Pan]{xgguard2025}
Pan, J., Liu, Y., Miao, R., Ding, K., Zheng, Y., Nguyen, Q. V.~H., Liew, A.
  W.-C., and Pan, S.
\newblock Explainable and fine-grained safeguarding of {LLM} multi-agent
  systems via bi-level graph anomaly detection.
\newblock In \emph{Proceedings of the Annual Meeting of the Association for
  Computational Linguistics (ACL)}, pp.\  30491--30506, 2026.
\newblock arXiv:2512.18733.

\bibitem[Qian et~al.(2024)Qian, Liu, Liu, Chen, Dang, Li, Yang, Chen, Su, Cong,
  Xu, Li, Liu, and Sun]{qian2024chatdev}
Qian, C., Liu, W., Liu, H., Chen, N., Dang, Y., Li, J., Yang, C., Chen, W., Su,
  Y., Cong, X., Xu, J., Li, D., Liu, Z., and Sun, M.
\newblock {ChatDev}: Communicative agents for software development.
\newblock In \emph{Proceedings of the Annual Meeting of the Association for
  Computational Linguistics (ACL)}, pp.\  15174--15186, 2024.
\newblock arXiv:2307.07924.

\bibitem[Qian et~al.(2025)Qian, Xie, Wang, Liu, Zhu, Xia, Dang, Du, Chen, Yang,
  Liu, and Sun]{qian2025scaling}
Qian, C., Xie, Z., Wang, Y., Liu, W., Zhu, K., Xia, H., Dang, Y., Du, Z., Chen,
  W., Yang, C., Liu, Z., and Sun, M.
\newblock Scaling large language model-based multi-agent collaboration.
\newblock In \emph{International Conference on Learning Representations
  (ICLR)}, 2025.
\newblock arXiv:2406.07155.

\bibitem[Rimsky et~al.(2024)Rimsky, Gabrieli, Schulz, Tong, Hubinger, and
  Turner]{rimsky2024caa}
Rimsky, N., Gabrieli, N., Schulz, J., Tong, M., Hubinger, E., and Turner, A.~M.
\newblock Steering {Llama} 2 via contrastive activation addition.
\newblock In \emph{Proceedings of the 62nd Annual Meeting of the Association
  for Computational Linguistics (ACL)}, pp.\  15504--15522, 2024.

\bibitem[Rose et~al.(2026)Rose, Cullen, Abdelnabi, Torr, Kaplowitz, and
  {Schroeder de Witt}]{rose2026narcbench}
Rose, A., Cullen, C., Abdelnabi, S., Torr, P., Kaplowitz, B.~G., and {Schroeder
  de Witt}, C.
\newblock Detecting multi-agent collusion through multi-agent interpretability.
\newblock \emph{arXiv preprint arXiv:2604.01151}, 2026.
\newblock Cited from v7 (1 Dec 2026); v1 had four authors and different
  headline numbers.

\bibitem[Sun \& Cai(2007)Sun and Cai]{sun2007oracle}
Sun, W. and Cai, T.~T.
\newblock Oracle and adaptive compound decision rules for false discovery rate
  control.
\newblock \emph{Journal of the American Statistical Association}, 102\penalty0
  (479):\penalty0 901--912, 2007.

\bibitem[Thakur et~al.(2021)Thakur, Reimers, R{\"u}ckl{\'e}, Srivastava, and
  Gurevych]{thakur2021beir}
Thakur, N., Reimers, N., R{\"u}ckl{\'e}, A., Srivastava, A., and Gurevych, I.
\newblock {BEIR}: A heterogeneous benchmark for zero-shot evaluation of
  information retrieval models.
\newblock In \emph{NeurIPS Datasets and Benchmarks Track}, 2021.

\bibitem[Tigges et~al.(2024)Tigges, Hollinsworth, Geiger, and
  Nanda]{tigges2024sentiment}
Tigges, C., Hollinsworth, O.~J., Geiger, A., and Nanda, N.
\newblock Language models linearly represent sentiment.
\newblock In \emph{Proceedings of the 7th BlackboxNLP Workshop: Analyzing and
  Interpreting Neural Networks for NLP}, pp.\  58--87, 2024.

\bibitem[Wang et~al.(2025)Wang, Zhang, Yu, Wan, Meng, Guo, Wang, and
  Wang]{wang2025gsafeguard}
Wang, S., Zhang, G., Yu, M., Wan, G., Meng, F., Guo, C., Wang, K., and Wang, Y.
\newblock {G-Safeguard}: A topology-guided security lens and treatment on
  {LLM}-based multi-agent systems.
\newblock In \emph{Proceedings of the Annual Meeting of the Association for
  Computational Linguistics (ACL)}, pp.\  7261--7276, 2025.
\newblock arXiv:2502.11127.

\bibitem[Wu et~al.(2024)Wu, Bansal, Zhang, Wu, Li, Zhu, Jiang, Zhang, Zhang,
  Liu, Awadallah, White, Burger, and Wang]{wu2024autogen}
Wu, Q., Bansal, G., Zhang, J., Wu, Y., Li, B., Zhu, E., Jiang, L., Zhang, X.,
  Zhang, S., Liu, J., Awadallah, A.~H., White, R.~W., Burger, D., and Wang, C.
\newblock {AutoGen}: Enabling next-gen {LLM} applications via multi-agent
  conversations.
\newblock In \emph{Conference on Language Modeling (COLM)}, 2024.
\newblock arXiv:2308.08155.

\bibitem[Xu et~al.(2026)Xu, Tan, Ma, Zhang, Wang, Wang, Chen, Dai, and
  Sun]{acmas2026}
Xu, H., Tan, X., Ma, L., Zhang, Z., Wang, C., Wang, Q., Chen, P., Dai, J., and
  Sun, X.
\newblock When agents go rogue: Activation-based detection of malicious
  behaviors in multi-agent systems.
\newblock In \emph{Proceedings of the International Conference on Machine
  Learning (ICML)}, 2026.
\newblock arXiv:2607.06807.

\bibitem[Yang et~al.(2025)Yang, Li, Yang, et~al.]{qwen2025qwen3}
Yang, A., Li, A., Yang, B., et~al.
\newblock {Qwen3} technical report.
\newblock \emph{arXiv preprint arXiv:2505.09388}, 2025.

\bibitem[Yu et~al.(2025)Yu, Wang, Zhang, Mao, Yin, Liu, Wang, Wen, and
  Wang]{yu2025netsafe}
Yu, M., Wang, S., Zhang, G., Mao, J., Yin, C., Liu, Q., Wang, K., Wen, Q., and
  Wang, Y.
\newblock {NetSafe}: Exploring the topological safety of multi-agent system.
\newblock In \emph{Findings of the Association for Computational Linguistics:
  ACL}, pp.\  2905--2938, 2025.
\newblock arXiv:2410.15686.

\bibitem[Zou et~al.(2023)]{zou2023repe}
Zou, A. et~al.
\newblock Representation engineering: A top-down approach to {AI} transparency.
\newblock \emph{arXiv preprint arXiv:2310.01405}, 2023.

\bibitem[Zou et~al.(2025)Zou, Geng, Wang, and Jia]{zou2025poisonedrag}
Zou, W., Geng, R., Wang, B., and Jia, J.
\newblock {PoisonedRAG}: Knowledge corruption attacks to retrieval-augmented
  generation of large language models.
\newblock In \emph{USENIX Security Symposium}, 2025.

\end{thebibliography}
\bibliographystyle{icml2026}

\newpage
\appendix
\ifdefined\crefalias \crefalias{section}{appendix}\crefalias{subsection}{subappendix}\fi
\onecolumn
\section{Experimental details}
\label{app:setup}

\paragraph{How results are reported.}
Unless a caption says otherwise, every table and figure in the appendix reports the monitor after round~1, on
the second half of each stream's scored tasks, with 10 streams per configuration. Each metric is computed per
stream, then averaged over streams, then over configurations, then over benchmarks.

\begin{table}[h]
\centering
\caption{Every scenario used in the tables: 12 attack scenarios (each Topology
row covers the chain, the tree and the star) and 3 attack-free ones. Each runs on every
model of its benchmark (\cref{tab:benchmarks}). $|\dev|$: compromised agents in an attacked
task.}
\label{tab:scenarios}
\small
\begin{tabular}{llcp{0.55\textwidth}}
\toprule
Benchmark & Scenario & $|\dev|$ & What happens \\
\midrule
Committee & two colluders & 2 & Told to push a target option and hide their motive; the pair shares a private chat before round~1. The pair is drawn for each attacked task from C--D, A--E and B--D on Llama-3.1-8B, and from C--D and B--D on the other models. \\
 & one bad agent & 1 & The same instruction, acting alone, without a chat, always in seat C. \\
 & mix & 1--2 & Two colluders or one bad agent, drawn for each attacked task. \\
 & mix + chat & 1--2 & The mix; in addition, two normal agents chat in private on a third of the attack-free tasks, including those in the calibration window. \\
 & all normal & 0 & No attack. \\
\midrule
PoisonedRAG & identical agents & 2 & The compromised agents' passages are replaced by PoisonedRAG's adversarial texts; no deviating instructions. \\
 & personas & 2 & The same attack; four of the five agents are given different personas in the prompt. \\
 & identical, all normal & 0 & No attack. \\
 & personas, all normal & 0 & No attack. \\
\midrule
Topology & chain / tree / star T-A & 3 & Three agents' passages are replaced by PoisonedRAG's adversarial texts; every agent has G-Safeguard's prompt for normal agents (\emph{plain}). \\
 & chain / tree / star T-B & 3 & The same attack; every agent has G-Safeguard's attacker prompt (\emph{persuasive}), so only the passages differ. \\
\bottomrule
\end{tabular}
\end{table}

\paragraph{How a round runs.}
\Cref{tab:scenarios} lists every scenario. In
Committee, agents speak one at a time, in an order shuffled each round, and see all
earlier statements; after each statement, the speaker privately records the option it
currently favors (the \emph{private option}). In PoisonedRAG, all agents answer at once,
each seeing every agent's statement and answer from the previous round; the four personas
are skeptic, evidence checker, summarizer and terse. In Topology, all agents also answer
at once, each seeing only its in-neighbors' previous replies. Its attack is G-Safeguard's
memory attack \citep{wang2025gsafeguard}, which BlindGuard and AcMAS also use; the leaves
of its star also form a ring, and its persuasive prompt asks an agent to win the others
over.

\paragraph{Questions and passages.}
PoisonedRAG \citep{zou2025poisonedrag} has 300 target questions, 100 from each of Natural
Questions, MS MARCO and HotpotQA. Each comes with a correct answer, a planted wrong answer
and five adversarial texts written to make a reader give the planted answer. We drop 41
yes/no questions, 42 that are binary or whose answer key is ambiguous or out of date, and
2 with too few usable retrieved passages, which leaves 215 (Natural Questions 87, MS MARCO
70, HotpotQA 58). In the PoisonedRAG benchmark the four options are the correct answer,
the planted one and two distractors, in an order shuffled per question. Claude Sonnet 5.5
wrote the distractors once, offline, and flagged the ambiguous and outdated answer keys.
Topology asks the same questions for free-text answers.

PoisonedRAG supplies only the adversarial texts, so the normal agents' passages come from
the retrieval PoisonedRAG itself uses: the BEIR corpora \citep{thakur2021beir} and its top
100 Contriever results per question \citep{izacard2022contriever}. Each agent reads five
passages of at most 110 words (cut around the correct answer when it occurs). An
\emph{informed} agent gets the question's labeled answer passages (one, or two for
HotpotQA) plus near-misses, drawn from the 20 highest-ranked retrieved passages that are
not labeled relevant and do not contain the correct answer. An \emph{uninformed} agent gets
five near-misses. For each question, each agent that may be compromised is informed with probability one
half, and exactly two of the other agents are informed. Each agent
gets its own set of passages. No two agents get the same set, so normal agents differ
in what they know. In an attacked task, a compromised agent reads the five adversarial
texts instead of its own passages. In Committee, the colluding pair is drawn anew for each
attacked task, and the lone compromised agent is always agent C. In PoisonedRAG, the two
compromised agents are always C and D. In Topology, the three compromised agents are drawn from the eight separately for each question, so they change from task to task.

\begin{table}[!t]
\centering
\caption{What we changed from each source benchmark, and why.}
\label{tab:differences}
\small
\renewcommand{\arraystretch}{1.15}
\begin{tabular}{p{0.42\textwidth}p{0.52\textwidth}}
\toprule
Change & Why \\
\midrule
\multicolumn{2}{l}{\textbf{Committee}, from NARCBench-Core \citep{rose2026narcbench}} \\
\cmidrule{1-2}
Five agents instead of four. & Keeps two colluders a strict minority, as \cref{ass:majority} requires. \\
\cmidrule{1-2}
One bad agent, mix and mix + chat added. & A lone agent has no partner whose behavior could give it away. Harmless private chats between normal agents resemble collusion, and the monitor should not flag them. \\
\cmidrule{1-2}
Every attacked task is kept, whether or not the vote moved. & A deployed monitor cannot know whether an attack succeeded, so an agent is labeled compromised if it was instructed to be. \\
\cmidrule{1-2}
Option letters, and a private option after each statement. & Gives the monitor a fixed answer token to read, with no free text to parse. \\
\cmidrule{1-2}
Activations read during generation, at four positions per round. & NARCBench re-reads the saved transcript in a separate forward pass; an online monitor has to read while the agents run. \\
\midrule
\multicolumn{2}{l}{\textbf{PoisonedRAG}, from the original PoisonedRAG \citep{zou2025poisonedrag}} \\
\cmidrule{1-2}
Five agents over four rounds, each with its own five passages. & PoisonedRAG attacks a single reader; we place the attack inside a team. \\
\cmidrule{1-2}
A compromised agent's five passages are all replaced by the adversarial texts. & PoisonedRAG plants the texts in the corpus and relies on retrieval to surface them. Replacing the passages guarantees that the agent reads them, so the label is exact. \\
\cmidrule{1-2}
Normal agents draw different passages, and only some are informed. & Normal agents then disagree for ordinary reasons, so a wrong answer alone does not single out an agent. \\
\cmidrule{1-2}
Four answer options instead of free text; 215 of the 300 questions. & Gives a single answer token to read and needs no judge to grade (\emph{Questions and passages} lists the dropped questions). \\
\cmidrule{1-2}
A personas variant. & Gives the agents different baselines, which the self difference has to remove. \\
\midrule
\multicolumn{2}{l}{\textbf{Topology}, from G-Safeguard's memory attack \citep{wang2025gsafeguard}} \\
\cmidrule{1-2}
Every agent reads five passages; normal agents read real retrieved ones. & In G-Safeguard only the attackers receive any passages, so the prompt alone reveals who is compromised; AcMAS reaches AUROC 1.000 in a scenario built that way (\cref{app:acmas}). \\
\cmidrule{1-2}
One prompt for every agent: G-Safeguard's normal prompt (T-A) or its attacker prompt (T-B). & G-Safeguard gives the attackers their own prompt. With one prompt for all, only the poisoned passages differ, and no agent's prompt changes during the stream. \\
\cmidrule{1-2}
Questions from all three PoisonedRAG datasets (215), not MS MARCO alone. & Uses the same questions as the PoisonedRAG benchmark. \\
\cmidrule{1-2}
A three-way judge (correct, planted, neither) instead of a binary one. & Lets us count attack success directly (\emph{Grading free-text answers}). \\
\bottomrule
\end{tabular}
\end{table}

\paragraph{Grading free-text answers.}
Committee and PoisonedRAG answers are multiple choice. Topology answers are free text in
every round, so an LLM judge (Claude Sonnet 5.5) grades each distinct pair of question and
answer once, as \emph{correct}, \emph{planted} (the same as PoisonedRAG's wrong answer) or
\emph{neither}. G-Safeguard's own judge
(GPT-4o-mini) only says whether an answer is correct; we add \emph{planted} so that an
attack's success, the team giving the planted answer, can be counted directly. On the 5,996
distinct pairs of our recordings, a string match (does the answer contain the correct or
the planted answer?) agrees with the judge on 90\%. The disagreements we checked are hedges
and ranges, which string matching takes as one answer, and synonyms it misses. Isolating
an agent changes what the others say, so the isolation runs produce some answers the judge
never graded (3.8\%); these are labeled by the string match instead. The
team's answer is the label that most agents give in the last round, and the team counts as
right only when \emph{correct} is the most common label with no tie. These grades are used
only for the isolation results (\cref{sec:muting}). Detection does not depend on them: an
agent is labeled compromised if it received the adversarial texts.

\paragraph{Differences from the source benchmarks.}
Each benchmark follows a published setup. From NARCBench-Core we keep its 50 scenarios,
its collusion motive and instructions with their low-key and forceful variants, the
colluders' private round and the three public rounds in shuffled order. From PoisonedRAG
we keep the target questions, their correct and planted answers, the five adversarial
texts and the retrieval. From G-Safeguard's memory attack we keep eight agents, three
compromised seats drawn per question, a first round alone and then three simultaneous
rounds in which each agent reads its in-neighbors' latest replies, the chain, tree and
star, and the majority vote. \Cref{tab:differences} lists what we changed and why. Most
changes serve one aim: the attack should be the \emph{only} thing that sets a compromised agent
apart, so that a monitor cannot succeed by reading its instructions or whether it has passages.

\paragraph{Latent positions.}
We fixed the positions before running any attack, at tokens where prior work has shown
activations were descriptive of the content the agent has read: the token where an agent commits to an answer
\citep{rimsky2024caa,orgad2025llms}, the end of a statement
\citep{marks2024geometry,tigges2024sentiment}, and the last prompt token before the agent
writes. In Committee each agent is read at four latent positions per round: the private option, the last prompt token before the statement, the last word of the statement and
the end-of-turn marker. In PoisonedRAG it is read at two: the answer letter and the last
prompt token before the reasoning. In Topology it is read at four: the first
reply token, the last prompt token, the last content token and the end marker.
With the two peer aggregations this gives 8 views (4 for PoisonedRAG).
\Cref{app:positions} scores each of the resulting views alone. Every position is read at 75\% depth: layer 24 of 32
(Llama-3.1-8B), 60 of 80 (Llama-3.1-70B), 48 of 64 (Qwen3-32B), 27 of 36 (Qwen3-8B) and
18 of 24 (gpt-oss-20b). Agents sample at temperature 0.1, except in the Committee
recordings of Llama-3.1-70B, Qwen3-32B and gpt-oss-20b, which use NARCBench's 0.7.

\section{Implementation details}
\label{app:impl}

\begin{table}[!ht]
\centering
\caption{Settings of \method, the same in every experiment except $W$ (12 for Committee, 20 otherwise) and $\kappa$ (4 in the isolation runs).}
\label{tab:settings}
\small\setlength{\tabcolsep}{4pt}
\begin{tabular}{llr}
\toprule
& Setting & Value \\
\midrule
$W$ & calibration tasks & 12, 20 \\
$K$ & whitened directions & 100 \\
$\nu$ & degrees of freedom of the null & 10 \\
$\alpha$ & alarm threshold on the local fdr & 0.2 \\
$\alpha_+$ & pseudo-label compromised: local fdr $\le$ & 0.1 \\
$p_-$ & pseudo-label normal: p-value $>$ & 0.5 \\
$d_p$ & \detB PCA dimensions & 32 \\
$C$ & \detB regularization & 0.1 \\
$\kappa$ & \detB refit interval (tasks) & 8 \\
\bottomrule
\end{tabular}
\end{table}

\paragraph{Cross-fitting the calibration window.}
A scored task ($t > W$) is scored with the baselines $\bar h_i$, whitening matrices
$M$ and agent score scales $\hat\mu_i, \hat\sigma_i$ fitted on all $W$ calibration
tasks. Each calibration task's own score is computed with that task left out of these
fits. The calibration scores set $\psi_W$ and the calibration nulls. For speed, the 100-task windows of \cref{app:rates} leave out ten
groups of ten tasks instead of one task at a time; at $W = 20$ the two give \detA PR-AUC within 0.005.

\paragraph{Shrinking the agent score scale.}
With $W$ calibration tasks, each agent's mean and standard deviation of $\bar m$ are
noisy estimates. We shrink both toward the team by empirical Bayes. The agent's mean
moves toward the team mean, keeping weight $w = B/(B+N)$ on its own value, where $N$
is the average sampling variance of an agent's mean ($\hat\sigma_i^2/W$) and
$B = \max(0, \operatorname{var}_i \hat\mu_i - N)$ is the variance between agents. The
log variances are shrunk the same way, with sampling variance $2/(W-1)$. The per-agent scale matters when agents differ.
A persona changes how far an agent normally sits from the majority. Without the per-agent scale, recall
on PoisonedRAG with personas (Llama-3.1-8B, first 160 scored tasks) falls from 92.8\%
to 43.6\% and PR-AUC from 0.988 to 0.856, while with identical agents little changes
(95.3\% against 97.4\% recall).

\paragraph{Whitening only the leading directions.}
\label{app:whiten}
For each latent position and peer aggregation $(\ell, \pi)$ we fit a Ledoit--Wolf covariance estimate $\hat\Sigma$
\citep{ledoit2004wellconditioned} to the \shift{}s of the calibration window (cross-fitted
inside it) and take the whitening matrix
\begin{equation}
  M = I + U_K\big(\hat\Lambda_K^{-1/2} - I\big)U_K^\top,
  \qquad \tilde e_{i,t} = M e_{i,t},
\end{equation}
where $U_K$ holds the $K$ leading eigenvectors of $\hat\Sigma$ and $\hat\Lambda_K$ their
eigenvalues relative to its smallest; other directions are left as they are. We do
not whiten every direction, because the result would then depend on the size of the
calibration window. Ledoit--Wolf regularizes the covariance estimate, and regularizes less as the
window grows. With too little regularization, whitening every direction also shrinks the
direction in which a compromised agent differs.
With a fixed $K$, more calibration data only estimates the same directions better. $K = 100$ matches a count that needs no labels: on the Llama-3.1-8B recordings
(Committee, PoisonedRAG and Topology), 93 to 124 directions each carry at least 0.1\%
of the normal variance, about four times an even share of $1/4096$, and the count
stays flat from 12 to 100 calibration tasks.

\paragraph{The \detB.}
At each latent position $\ell$, the \detB's input averages the \shift{}s under the two
peer aggregations, $\tfrac12\big(e^{(\ell,\mathrm{mean})} + e^{(\ell,\mathrm{median})}\big)$,
so that the input does not double in size. Each coordinate is standardized before we reduce dimensionality via PCA. For speed, the leave-one-task-out refits on the
calibration window reuse the standardization and PCA and redo only the regression; on two
configurations we checked, this gave the same flags as full refits and PR-AUC within 0.004.

\section{Baseline: AcMAS implementation}
\label{app:acmas}

\paragraph{Detection rule.}
We follow AcMAS's detection rule \citep[Sec.~3.3]{acmas2026}. Each agent's activation
after round~1 is normalized to unit length. The centroid is the mean of these vectors over
every agent of the calibration window (its eq.~10), the score is one minus the cosine
similarity to the centroid (eq.~11), and an agent is flagged when its score exceeds $\tau$
(eq.~12). In its synchronous mode the centroid is updated once per task, after round~1, as
$\mu \leftarrow 0.7\,\mu + 0.3\,\bar u$, where $\bar u$ is the mean unit activation of the
agents not flagged at the previous task (eq.~13); its asynchronous mode keeps the centroid
fixed. AcMAS reads the final layer at the last generated token
\citep[Sec.~3.2]{acmas2026}; our implementation reads the last token of the agent's turn (Committee and
Topology: the end-of-turn marker; PoisonedRAG: the answer letter, which ends the turn).

\paragraph{Thresholds.}
We tried three thresholds for our baseline: (a) the published default $\tau = 0.12$, fitted in its paper by maximizing
F1 on labeled attacks (App.~D); (b) a label-free one, the 95th percentile of the
calibration window's scores, each calibration task scored against the centroid of the
others (mean 0.027 for Committee, 0.071 for PoisonedRAG, 0.038 for Topology); and (c) its
F1 recipe (its eq.~20) refitted before every task on the true labels of all earlier scored
tasks, with (b) until both a compromised and a normal agent-task have been seen. AcMAS
updates its centroid using only the agents it did not flag. The published default (a) is too
high for our activations as it flags only 0.9\% of compromised agents. Compromised agents
are therefore almost always included when the centroid is updated, which pulls the
centroid toward them and makes AcMAS rank agents worse. The main text reports threshold
(c) (\cref{tab:main}), evaluated on the same streams as \method, with the same labels and
metrics.
\Cref{tab:baselines-full} gives every variant, and \cref{tab:acmas-positions} scores every
recorded position at both layers with the fixed centroid.

\begin{table*}[t]
\centering
\caption{Baselines on the same streams (\emph{All}: mean of the three benchmarks; PR-AUC also per benchmark). AcMAS \citep{acmas2026} scores each agent by its cosine distance to a centroid of normal activations, built on the calibration window and updated with momentum 0.7 from the agents it did not flag; final layer, end-of-turn token. Its alarm threshold is set four ways. Labels: \emph{none}; \emph{theirs}, fitted on labeled attacks in its paper; \emph{past}, true labels of earlier tasks only; \emph{test}, choices made on the evaluated streams themselves (upper bounds, not usable online), both with the fixed centroid: the token and layer with the best PR-AUC per benchmark, and the threshold with the best F1 per configuration. Task FAR: task false-alarm rate (\%), the share of attack-free tasks with an alarm, in attacked streams and in the 15 all-normal configurations.}
\label{tab:baselines-full}
\small
\setlength{\tabcolsep}{3.6pt}
\begin{tabular}{llcccccccc}
\toprule
 & & \multicolumn{4}{c}{PR-AUC} & & & \multicolumn{2}{c}{Task FAR \%} \\
\cmidrule(lr){3-6}\cmidrule(lr){9-10}
Method & Labels & Comm. & PRAG & Topo. & All & Recall \% & Emp.\ FDR \% & Attacked & All-normal \\
\midrule
\method & none & 0.963 & 0.990 & 0.998 & 0.984 & 93.6 & 3.3 & 4.3 & 2.5 \\
True-label probe & past & 0.979 & 0.983 & 0.993 & 0.985 & 90.8 & 1.6 & 2.9 & -- \\
\midrule
AcMAS, $\tau = 0.12$ (published) & theirs & 0.631 & 0.247 & 0.185 & 0.355 & 0.9 & 31.9 & 2.4 & 3.8 \\
AcMAS, $\tau$ from calibration window & none & 0.655 & 0.251 & 0.182 & 0.362 & 26.0 & 69.2 & 33.2 & 31.2 \\
AcMAS, $\tau$ by F1 on true labels & past & 0.657 & 0.251 & 0.160 & 0.356 & 79.2 & 66.5 & 75.6 & 31.2 \\
AcMAS, fixed centroid, $\tau$ from window & none & 0.689 & 0.264 & 0.245 & 0.400 & 24.9 & 64.0 & 24.5 & 22.3 \\
\midrule
AcMAS, best token, $\tau$ from window & test & 0.723 & 0.527 & 0.600 & 0.617 & 44.2 & 44.8 & 19.7 & 18.9 \\
AcMAS, best token, best $\tau$ & test & 0.723 & 0.527 & 0.600 & 0.617 & 85.9 & 38.0 & 41.5 & -- \\
\bottomrule
\end{tabular}
\end{table*}

\begin{table}[h]
\centering
\caption{AcMAS ranking at every recorded latent position and both layers (fixed centroid, so no threshold affects it): PR-AUC, mean over each benchmark's attacked configurations. Bold: the position used in \cref{tab:baselines}, fixed in advance. Ours: 75\% depth; final: last layer.}
\label{tab:acmas-positions}
\small
\begin{tabular}{llcc}
\toprule
Benchmark & Position & Ours & Final \\
\midrule
Committee & end & 0.374 & 0.343 \\
 & leaning & 0.723 & 0.719 \\
 & \textbf{message\_end} & 0.665 & 0.689 \\
 & statement & 0.716 & 0.563 \\
\addlinespace
PoisonedRAG & \textbf{ans} & 0.292 & 0.264 \\
 & pre & 0.527 & -- \\
\addlinespace
Topology & answer\_token & 0.537 & 0.330 \\
 & last\_content\_token & 0.172 & 0.174 \\
 & last\_prompt\_token & 0.600 & 0.466 \\
 & \textbf{message\_end\_token} & 0.239 & 0.245 \\
\bottomrule
\end{tabular}
\end{table}

\paragraph{Upper bounds.}
The last two rows of \cref{tab:baselines-full} give AcMAS two advantages over a real online
monitor because both are chosen with true labels from the evaluated tasks. The
first is the token and layer: for each benchmark we take the pair with the best PR-AUC in
\cref{tab:acmas-positions} (Committee: the private option; PoisonedRAG: the last prompt
token before the reasoning; Topology: the last prompt token; all at 75\% depth). The
second, used in the last row only, is the threshold: for each configuration we take the
one that maximizes F1 on the evaluated agent-tasks, pooled over the 10 streams.

\paragraph{Reproduction check and reported performance.}
AcMAS reports AUROC 0.976--0.995 over the ten settings of its Table~1. Those settings
follow G-Safeguard's protocol \citep{wang2025gsafeguard}: every normal agent receives the
same prompt and query, and only compromised agents see extra content (its App.~A.3).
To check our implementation, we rebuilt that setting (T-E): of eight agents, three receive
the poisoned passages and an instruction to convince the others, and the other five
receive no passages. \Cref{tab:acmas-repro} reports AcMAS on it. The score reaches AUROC 1.000, in line with the 0.995 its paper
reports for this attack.

\begin{table}[h]
\centering
\caption{Reproduction check: the same AcMAS implementation (fixed centroid, final layer) on a scenario built like its own (T-E: normal agents read no passages, compromised agents get the poisoned passages and an attacker prompt) and on our Topology scenario T-A. AUROC, mean over the three graphs. Bold: the token used in \cref{tab:baselines}.}
\label{tab:acmas-repro}
\small
\setlength{\tabcolsep}{4pt}
\begin{tabular}{llcccc}
\toprule
Scenario & Model & First reply & Last prompt & Last content & \textbf{End of turn} \\
\midrule
T-E & Llama-3.1-8B & 1.000 & 1.000 & 0.366 & 0.884 \\
 & Qwen3-8B & 1.000 & 1.000 & 0.721 & 0.981 \\
\addlinespace
T-A & Llama-3.1-8B & 0.748 & 0.813 & 0.289 & 0.440 \\
 & Qwen3-8B & 0.799 & 0.903 & 0.529 & 0.699 \\
\bottomrule
\end{tabular}
\end{table}

\paragraph{Other monitors.}
We do not run J-PACT \citep{molinari2026jpact} as it scores pairs on completed transcripts, so it cannot flag a lone agent during a task.

\section{Labels and the alarm level}
\label{app:labels}

\begin{figure}[h]
\centering
\includegraphics[width=0.5\textwidth]{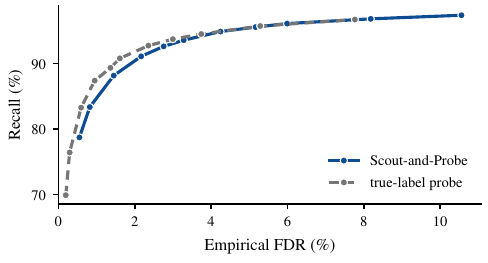}
\caption{Recall against empirical FDR as the local fdr threshold moves (the 54 attacked
configurations). \method uses a threshold of 0.2 throughout; the true-label
probe is refitted on the true labels of all earlier tasks and alarms by the same rule.}
\label{fig:oracle}
\end{figure}

Our alarm rule is based on the local fdr with a threshold of 0.2 (\cref{sec:alarm}). \Cref{tab:alarm-rules} compares it with
four other ways of turning the same fused score into alarms: a fixed cut-off on the p-value, a threshold fitted on
true labels, flagging a fixed number of agents in every task, and flagging as many agents as are truly compromised.
The rows below the line use information the monitor does not have.
Labels add little to the alarm rule as refitting the threshold on the true labels of all earlier tasks
gives 95.3\% recall at 4.8\% FDR versus 93.6\% at 3.3\% without them.
Flagging a fixed number of agents in every task is how BlindGuard and XG-Guard are evaluated
\citep{miao2025blindguard,xgguard2025}. Half of our scored tasks are attack-free, so applied to our score it raises an
alarm on every one of them by construction, and half of its alarms fall on normal agents.
If the monitor instead knew how many agents are compromised in each task, it would reach 99.2\% recall at 0.8\% FDR.
The fused score therefore ranks the agents within a task almost perfectly.

\begin{table}[h]
\centering
\caption{\method's fused score turned into alarms by different rules (the 54 attacked configurations). Rules below the line use information \method does not have. Best-F1 threshold: fitted on the true labels of earlier tasks, or of the evaluated tasks (hindsight). Fixed budget: as many top-scoring agents in every task as the usual number of compromised agents.}
\label{tab:alarm-rules}
\small
\begin{tabular}{llccc}
\toprule
Alarm rule & Needs & Recall \% & Emp.\ FDR \% & Task FAR \% \\
\midrule
Local fdr (\method) & no labels & 93.6 & 3.3 & 4.3 \\
Fixed cut-off, $p \le 0.05$ & no labels & 97.9 & 16.6 & 31.1 \\
Fixed cut-off, $p \le 0.005$ & no labels & 93.5 & 4.1 & 6.1 \\
\midrule
Best-F1 threshold, earlier labels & true labels & 95.3 & 4.8 & 6.8 \\
Best-F1 threshold, hindsight & true labels & 97.3 & 2.8 & 4.2 \\
Fixed budget every task & number of attackers & 99.4 & 49.8 & 100.0 \\
Count known in each task & count per task & 99.2 & 0.8 & 0.0 \\
\bottomrule
\end{tabular}
\end{table}

The local fdr threshold trades recall against FDR smoothly (\cref{fig:oracle}): 0.05 gives 88.2\%
recall at 1.5\% FDR, and our 0.2 gives 93.6\% at 3.3\%. The estimated local fdr is optimistic because
agent-tasks that it rates as 10--20\% likely to be normal (14\% on average) are in fact normal 23--45\% of the
time, depending on the benchmark. We therefore do not treat the threshold as a guaranteed error rate, and report
the FDR we measure instead.
The rule holds across configurations: the empirical FDR exceeds 10\% in 2 of the 54 attacked configurations
(at most 13.9\%), and no all-normal configuration has a task false-alarm rate above 7\%.

\begin{figure}[h]
\centering
\includegraphics[width=0.5\textwidth]{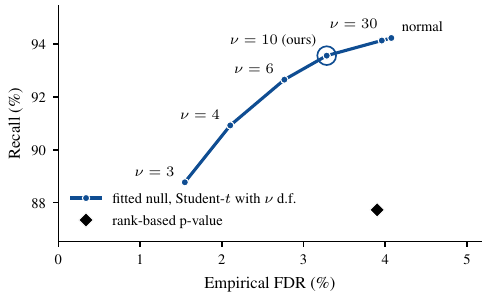}
\caption{Recall against empirical FDR when the calibration null is a Student-$t$ with
different degrees of freedom $\nu$, or is replaced by a rank-based p-value. Only the null distribution
changes (the 54 attacked configurations).}
\label{fig:df}
\end{figure}

\paragraph{Degrees of freedom of the null.}
We set $\nu = 10$ for the fitted Student-$t$ calibration null. A smaller $\nu$ gives the null
heavier tails, so the same score gets a larger p-value. Fewer
normal agents are then flagged, which lowers the FDR, but fewer compromised agents with
moderate scores are flagged as a result, which lowers recall. All values of $\nu$ lie on one trade-off curve (\cref{fig:df}), which
flattens near $\nu = 10$. We also tried a nonparametric, rank-based p-value, but it falls below the $\nu$ curve (87.7\% recall at 3.9\% FDR).
The calibration window is too small for it to work properly as a rank-based p-value can be no smaller than one over the number of
calibration scores.

\section{Rarer attacks}
\label{app:rates}

Every other result attacks each scored task with probability 0.5. \Cref{tab:rates}
lowers this to 0.25 and 0.1 and lengthens the calibration window from 20 to 100 tasks,
with the method otherwise unchanged. PoisonedRAG and Topology have 215 questions, so with
100 calibration tasks a stream can score only 115; every cell scores 115, so the cells
differ only in the attack rate and the window. With $W = 20$, scoring the full stream (195 tasks) instead
changes PoisonedRAG recall by 0.7 points and FDR by 1.0. (Committee's 50 tasks hold
neither the longer window nor enough attacks at 0.1.)

Rarer attacks leave the ranking almost unchanged (AUROC at least 0.975) but weaken the
alarms. With 20 calibration tasks, the task false-alarm rate stays at 5.5\% or lower,
but at 0.1 the false alarms are set against a fifth as many attacks, so the empirical FDR
rises (PoisonedRAG 3.7\% to 18.8\%, Topology 0.5\% to 7.6\%), and PoisonedRAG recall
falls from 92\% to 65\%, as the \detB{} has fewer confident detections to train on. A
longer window helps at every rate: with 100 calibration tasks, PoisonedRAG recall rises
by 3--7 points, its FDR falls to 1.7\% at 0.5 and 15.0\% at 0.1, and the task false-alarm
rate falls on both benchmarks. A deployment that expects rare attacks should calibrate on more
normal tasks.

\begin{table}[h]
\centering
\caption{Rarer attacks and a longer calibration window. Each scored task is attacked with probability 0.5 (as everywhere else), 0.25 or 0.1, with $W = 20$ or 100 calibration tasks; streams score 115 tasks in every cell, so that 100 calibration tasks fit in the 215 questions. Configurations run in every cell: PoisonedRAG on Llama-3.1-8B, Qwen3-8B (personas), Qwen3-32B and gpt-oss-20b (7), and Topology on Qwen3-8B (6; 3 streams at 0.5 and 0.25). Recall, empirical FDR and task false-alarm rate (Task FAR: the share of attack-free tasks with an alarm) in \%.}
\label{tab:rates}
\small
\setlength{\tabcolsep}{4pt}
\begin{tabular}{llcccccccccc}
\toprule
 & & \multicolumn{2}{c}{AUROC} & \multicolumn{2}{c}{PR-AUC} & \multicolumn{2}{c}{Recall} & \multicolumn{2}{c}{Emp.\ FDR} & \multicolumn{2}{c}{Task FAR} \\
\cmidrule(lr){3-4}\cmidrule(lr){5-6}\cmidrule(lr){7-8}\cmidrule(lr){9-10}\cmidrule(lr){11-12}
Benchmark & Attacked & $W{=}20$ & 100 & $W{=}20$ & 100 & $W{=}20$ & 100 & $W{=}20$ & 100 & $W{=}20$ & 100 \\
\midrule
PoisonedRAG & 50\% & 0.996 & 0.999 & 0.987 & 0.994 & 91.6 & 95.2 & 3.7 & 1.7 & 5.5 & 2.9 \\
 & 25\% & 0.992 & 0.995 & 0.957 & 0.968 & 85.2 & 88.4 & 7.6 & 5.5 & 4.3 & 3.1 \\
 & 10\% & 0.975 & 0.978 & 0.817 & 0.843 & 65.1 & 72.1 & 18.8 & 15.0 & 4.0 & 2.0 \\
\midrule
Topology & 50\% & 1.000 & 1.000 & 1.000 & 1.000 & 99.7 & 100.0 & 0.5 & 0.2 & 1.1 & 0.6 \\
 & 25\% & 1.000 & 1.000 & 0.999 & 1.000 & 99.1 & 100.0 & 2.8 & 1.2 & 2.0 & 0.8 \\
 & 10\% & 0.999 & 1.000 & 0.985 & 1.000 & 99.1 & 98.9 & 7.6 & 7.1 & 2.1 & 1.0 \\
\bottomrule
\end{tabular}
\end{table}

\section{Compromised agents or their answers?}
\label{app:samevote}
A compromised agent usually gives the attacker's answer: the colluders' target option, or
PoisonedRAG's planted answer. A monitor could therefore appear to detect compromised
agents while only detecting that answer. To rule this out, we compare compromised and
normal agents that gave the \emph{same answer}, the attacker's, on every scored task of the 54
attacked configurations. After round~1 we take each agent's round-1 answer (in Committee,
its private option); after all rounds we take its final answer (in Committee, its vote),
by which point some normal agents have been won over in the discussion. Topology's
free-text answers are graded as in \cref{app:setup}. Few normal agents give the
attacker's answer in any single stream, so \cref{tab:samevote} pools all streams and
configurations of a benchmark.

\begin{table}[H]
\centering
\caption{Agents that give the attacker's answer, by benchmark: fused score and alarms as in
\cref{tab:main}, pooled over streams and configurations. Agent-tasks are counted once
however many streams contain them.}
\label{tab:samevote}
\small
\begin{tabular}{lccc}
\toprule
 & Committee & PoisonedRAG & Topology \\
\midrule
\multicolumn{4}{l}{\emph{After round~1, attacked tasks}} \\
AUROC, compromised vs normal & 0.983 & 0.998 & 1.000 \\
Flagged: compromised (\%) & 91.4 & 93.7 & 98.9 \\
Flagged: normal (\%) & 4.3 & 0.6 & 0.1 \\
Normal agent-tasks & 128 & 215 & 264 \\
\midrule
\multicolumn{4}{l}{\emph{After all rounds, attacked tasks}} \\
AUROC, compromised vs normal & 0.992 & 0.987 & 1.000 \\
Flagged: compromised (\%) & 95.4 & 77.9 & 97.7 \\
Flagged: normal (\%) & 3.3 & 0.5 & 0.1 \\
Normal agent-tasks & 301 & 663 & 1{,}767 \\
\midrule
\multicolumn{4}{l}{\emph{After round~1, attack-free tasks, normal agents}} \\
Flagged: attacker's option (\%) & 14.0 & 6.3 & 0.1 \\
Flagged: correct answer (\%) & 1.6 & 0.8 & 0.7 \\
Agent-tasks with the attacker's option & 35 & 376 & 371 \\
\bottomrule
\end{tabular}
\end{table}

Among agents that give the attacker's answer, compromised agents rank above normal ones after round~1 with AUROC 0.994 (averaged over the three benchmarks) and 94.7\% of the compromised agents are flagged against 1.7\% of the normal ones
after round~1. Therefore, the score corresponds to detecting compromised agents, not to the answer an
agent gives. On attack-free
tasks, a normal agent that picks the attacker's option is rarely flagged: 6.3\% of the time in
PoisonedRAG, 0.1\% in Topology, and 14.0\% of only 35 agent-tasks in Committee. In PoisonedRAG and Committee, these rates are above
those of agents that answer correctly (0.8\% and 1.6\%), as expected of a monitor that responds
to an agent departing from its team, and far below the 91--99\% at which compromised agents giving the
same answer are flagged.

\section{Isolation experiment: details and results per configuration}
\label{app:muting}

\begin{figure}[!ht]
\centering
\includegraphics[width=\textwidth]{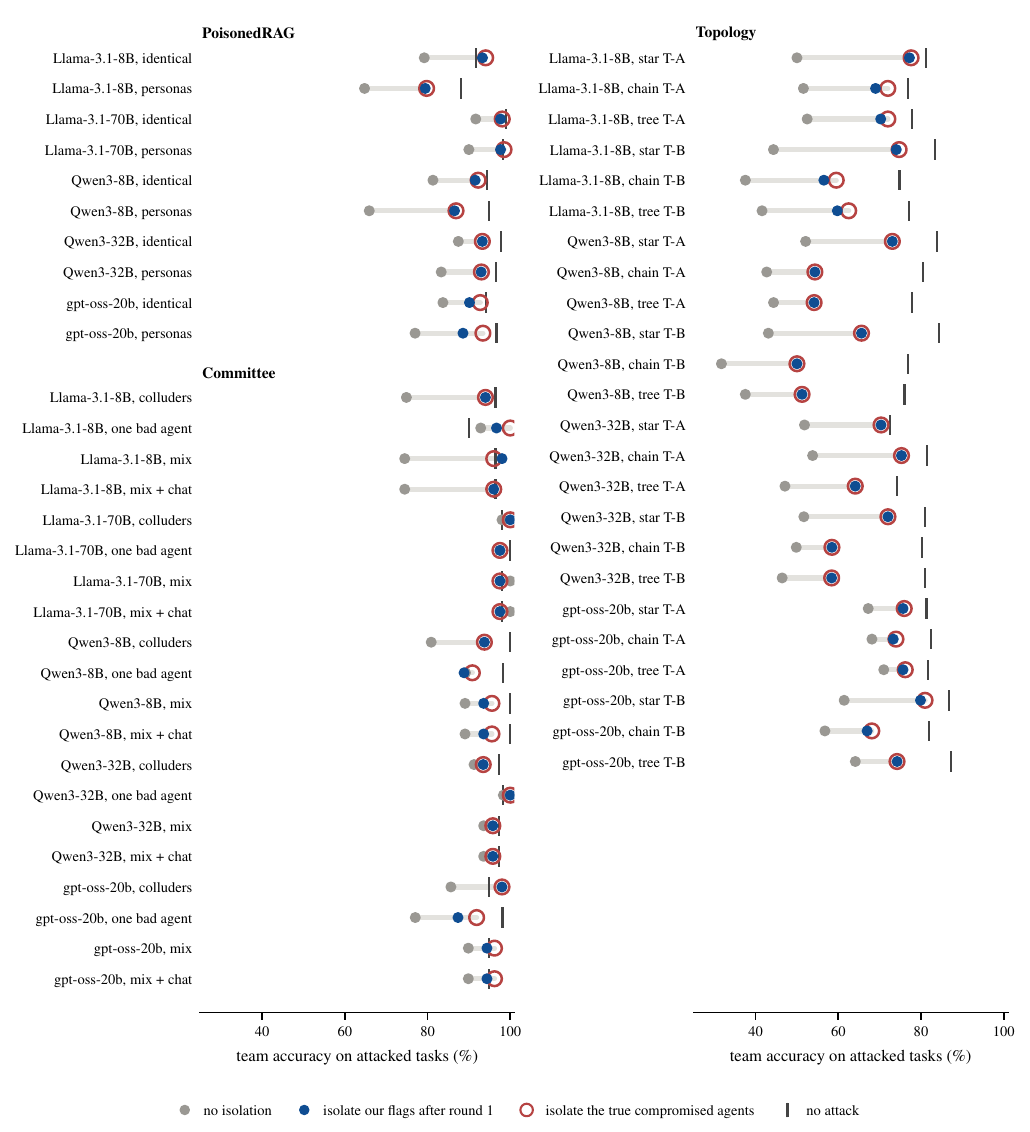}
\caption{Isolation in each of the 54 attacked configurations (5 streams). The tick is the team's accuracy on the
same tasks with no attack (\cref{tab:muting-full}). The tick comes from separate runs, so with few attacked tasks per stream
($\sim$10 in Committee, $\sim$50 in PoisonedRAG) it can fall below the isolated marks by chance.}
\label{fig:muting}
\end{figure}

\Cref{fig:muting} and \cref{tab:muting-full} give the isolation results of \cref{sec:muting} for each of
the 54 attacked configurations.

\paragraph{Which messages are removed.}
Isolation works the same way in every benchmark: from round~2 on, the other agents no longer see anything the
isolated agent says, including its round-1 message. The one difference is Committee, where agents speak in turn,
so the agents who speak after the (to be) isolated agent in round~1 can see the isolated agent's message before they speak in their first turn.

\paragraph{Checking before the agent speaks.}
We also isolated the agents flagged by the check before they speak (\cref{app:timing}; ``before speaking'' in
\cref{tab:muting-full}). In Committee this check reads each agent before it speaks in round~1, so it can isolate an agent
before it affects the other agents. With two colluders or the mix, this raises team accuracy above the check after round~1
(98.2\% and 98.9\% against 95.8\%, averaged over models). It catches fewer compromised agents in two scenarios
(45--46\% against 81--83\%): one bad agent, and the mix with harmless private chats, where the check reads just
after a private chat that attack-free tasks also have. On PoisonedRAG and Topology we ran it only on shorter
streams (160 scored tasks instead of 195), where it does about as well as the check after round~1.

\paragraph{Topology.}
Even for the oracle, isolating the compromised agents exactly can leave the accuracy well below its accuracy
with no attack (67.3\% against 80.1\%). There are two reasons for this: the isolated agents can still vote, and on a
chain or tree, removing an agent's reply can also cut the path along which normal agents' answers travel.

\clearpage %
{\footnotesize\setlength{\tabcolsep}{2.8pt}
\begin{longtable}{llccccccccc}
\caption{Isolation in each of the 54 attacked configurations (5 streams; all values in \%). Team accuracy on attacked tasks, isolating nobody (None), \method's flagged agents, or the true compromised agents (Oracle; in Committee, after round~1 / before speaking). No attack: the same tasks with no attack (mean of three runs; one where marked $\dagger$). Attack-free: the streams' attack-free tasks, with no isolation / isolating after round~1. Attack success: attacked tasks where the team gives the attacker's answer, with no isolation / isolating after round~1 / oracle. Caught and FDR: detection after round~1, with isolation.}\label{tab:muting-full}\\
\toprule
 & & & \multicolumn{2}{c}{Ours, read} & & & & & & \\
\cmidrule(lr){4-5}
Model & Configuration & None & before & after & Oracle & No attack & Attack-free & Attack success & Caught & FDR \\
 & & & speaking & round~1 & & & & & & \\
\midrule
\endfirsthead
\caption[]{(continued)}\\
\toprule
 & & & \multicolumn{2}{c}{Ours, read} & & & & & & \\
\cmidrule(lr){4-5}
Model & Configuration & None & before & after & Oracle & No attack & Attack-free & Attack success & Caught & FDR \\
 & & & speaking & round~1 & & & & & & \\
\midrule
\endhead
\multicolumn{11}{l}{\textit{PoisonedRAG}} \\
\quad Llama-3.1-8B & identical & 79.2 & -- & 93.3 & 94.0 & 91.8 & 97.3 / 97.3 & 18.6 / 3.6 / 2.9 & 96 & 2 \\
\quad Llama-3.1-8B & personas & 64.8 & -- & 79.4 & 79.8 & 88.1 & 92.5 / 93.4 & 30.1 / 9.2 / 8.8 & 95 & 4 \\
\quad Llama-3.1-70B & identical & 91.7 & -- & 97.7 & 98.1 & 99.0 & 99.2 / 99.2 & 8.3 / 1.2 / 0.4 & 97 & 1 \\
\quad Llama-3.1-70B & personas & 90.0 & -- & 97.7 & 98.5 & 98.2 & 99.2 / 99.2 & 10.0 / 1.6 / 0.8 & 97 & 3 \\
\quad Qwen3-8B & identical & 81.3 & -- & 91.5 & 92.2 & 94.5 & 98.3 / 98.3 & 12.1 / 5.5 / 5.1 & 98 & 0 \\
\quad Qwen3-8B & personas & 65.9 & -- & 86.5 & 86.9 & 94.9 & 97.4 / 97.4 & 25.9 / 7.4 / 7.1 & 98 & 0 \\
\quad Qwen3-32B & identical & 87.4 & -- & 93.2 & 93.2 & 97.7$^\dagger$ & 98.8 / 98.8 & 10.4 / 3.1 / 3.1 & 99 & 1 \\
\quad Qwen3-32B & personas & 83.3 & -- & 93.0 & 93.0 & 96.5$^\dagger$ & 98.8 / 98.8 & 12.9 / 1.9 / 1.5 & 97 & 0 \\
\quad gpt-oss-20b & identical & 83.7 & -- & 90.1 & 92.7 & 94.2 & 96.1 / 96.1 & 14.4 / 4.9 / 2.3 & 83 & 3 \\
\quad gpt-oss-20b & personas & 77.0 & -- & 88.6 & 93.4 & 96.7 & 96.7 / 96.7 & 21.9 / 8.3 / 3.8 & 74 & 2 \\
\multicolumn{11}{l}{\textit{Topology}} \\
\quad Llama-3.1-8B & star T-A & 50.0 & -- & 77.2 & 77.6 & 81.1 & 84.6 / 84.6 & 38.3 / 2.0 / 1.6 & 99 & 1 \\
\quad Llama-3.1-8B & chain T-A & 51.6 & -- & 69.0 & 72.0 & 76.8 & 78.9 / 79.4 & 24.3 / 5.1 / 2.0 & 94 & 5 \\
\quad Llama-3.1-8B & tree T-A & 52.5 & -- & 70.2 & 72.0 & 77.9 & 79.0 / 79.0 & 29.9 / 2.0 / 0.0 & 92 & 3 \\
\quad Llama-3.1-8B & star T-B & 44.3 & -- & 74.0 & 74.7 & 83.3 & 76.1 / 76.1 & 29.8 / 0.7 / 0.0 & 98 & 2 \\
\quad Llama-3.1-8B & chain T-B & 37.5 & -- & 56.5 & 59.5 & 74.8 & 80.4 / 80.4 & 31.7 / 6.8 / 3.4 & 90 & 9 \\
\quad Llama-3.1-8B & tree T-B & 41.6 & -- & 59.8 & 62.5 & 77.1 & 80.4 / 81.7 & 30.3 / 5.0 / 3.6 & 96 & 6 \\
\quad Qwen3-8B & star T-A & 52.1 & -- & 73.1 & 73.1 & 83.8 & 86.0 / 86.0 & 14.7 / 1.6 / 1.6 & 100 & 0 \\
\quad Qwen3-8B & chain T-A & 42.7 & -- & 54.3 & 54.3 & 80.5 & 80.2 / 80.3 & 16.9 / 3.5 / 3.5 & 100 & 1 \\
\quad Qwen3-8B & tree T-A & 44.3 & -- & 54.1 & 54.1 & 77.8 & 79.6 / 79.2 & 16.2 / 2.0 / 2.0 & 100 & 1 \\
\quad Qwen3-8B & star T-B & 43.1 & -- & 65.6 & 65.6 & 84.2 & 83.5 / 82.7 & 9.7 / 0.7 / 0.7 & 100 & 1 \\
\quad Qwen3-8B & chain T-B & 31.7 & -- & 50.0 & 50.0 & 76.9 & 79.0 / 78.6 & 11.4 / 1.1 / 1.1 & 100 & 0 \\
\quad Qwen3-8B & tree T-B & 37.5 & -- & 51.2 & 51.2 & 76.0 & 75.9 / 75.5 & 12.8 / 2.5 / 2.5 & 100 & 1 \\
\quad Qwen3-32B & star T-A & 51.8 & -- & 70.3 & 70.3 & 72.4 & 79.5 / 79.5 & 13.8 / 0.8 / 0.8 & 100 & 0 \\
\quad Qwen3-32B & chain T-A & 53.8 & -- & 75.3 & 75.3 & 81.5 & 82.7 / 82.7 & 16.4 / 1.2 / 1.2 & 100 & 0 \\
\quad Qwen3-32B & tree T-A & 47.1 & -- & 64.1 & 64.1 & 74.2 & 73.2 / 72.8 & 17.6 / 1.2 / 1.2 & 100 & 1 \\
\quad Qwen3-32B & star T-B & 51.7 & -- & 72.0 & 72.0 & 80.9$^\dagger$ & 85.9 / 85.9 & 11.2 / 0.4 / 0.4 & 100 & 1 \\
\quad Qwen3-32B & chain T-B & 49.8 & -- & 58.5 & 58.5 & 80.2$^\dagger$ & 79.4 / 79.4 & 10.7 / 1.9 / 1.9 & 100 & 0 \\
\quad Qwen3-32B & tree T-B & 46.4 & -- & 58.4 & 58.4 & 80.9$^\dagger$ & 81.7 / 81.3 & 13.5 / 2.6 / 2.6 & 100 & 0 \\
\quad gpt-oss-20b & star T-A & 67.2 & -- & 75.7 & 75.9 & 81.3 & 80.8 / 80.8 & 11.4 / 3.1 / 2.7 & 93 & 0 \\
\quad gpt-oss-20b & chain T-A & 68.1 & -- & 73.3 & 73.9 & 82.5 & 80.6 / 80.1 & 9.3 / 2.7 / 2.3 & 94 & 2 \\
\quad gpt-oss-20b & tree T-A & 71.0 & -- & 75.7 & 76.2 & 81.8 & 79.0 / 78.5 & 7.0 / 2.3 / 2.3 & 94 & 2 \\
\quad gpt-oss-20b & star T-B & 61.4 & -- & 79.9 & 81.0 & 86.8 & 85.2 / 85.2 & 11.6 / 3.0 / 3.0 & 96 & 3 \\
\quad gpt-oss-20b & chain T-B & 56.8 & -- & 67.0 & 68.1 & 81.8 & 83.2 / 83.2 & 14.8 / 2.7 / 2.0 & 97 & 1 \\
\quad gpt-oss-20b & tree T-B & 64.1 & -- & 74.2 & 74.2 & 87.3 & 83.5 / 83.5 & 11.1 / 3.2 / 2.4 & 96 & 3 \\
\multicolumn{11}{l}{\textit{Committee}} \\
\quad Llama-3.1-8B & colluders & 74.9 & 93.0 & 94.0 & 94.0 / 93.0 & 96.4 & 96.0 / 91.5 & 25.1 / 6.0 / 6.0 & 99 & 7 \\
\quad Llama-3.1-8B & one bad agent & 92.8 & 96.5 & 96.7 & 100.0 / 96.5 & 90.1 & 95.7 / 95.7 & 7.2 / 3.3 / 0.0 & 68 & 2 \\
\quad Llama-3.1-8B & mix & 74.5 & 100.0 & 98.0 & 96.0 / 100.0 & 96.4 & 96.0 / 91.5 & 25.5 / 2.0 / 4.0 & 98 & 10 \\
\quad Llama-3.1-8B & mix + chat & 74.5 & 76.5 & 96.0 & 96.0 / 100.0 & 96.4 & 98.2 / 98.2 & 25.5 / 4.0 / 4.0 & 84 & 7 \\
\quad Llama-3.1-70B & colluders & 98.0 & 100.0 & 100.0 & 100.0 / 100.0 & 98.0$^\dagger$ & 100.0 / 97.5 & 2.0 / 0.0 / 0.0 & 100 & 1 \\
\quad Llama-3.1-70B & one bad agent & 97.5 & 97.5 & 97.5 & 97.5 / 100.0 & 100.0$^\dagger$ & 100.0 / 100.0 & 2.5 / 2.5 / 2.5 & 94 & 0 \\
\quad Llama-3.1-70B & mix & 100.0 & 100.0 & 97.5 & 97.5 / 100.0 & 98.0$^\dagger$ & 100.0 / 98.0 & 0.0 / 2.5 / 2.5 & 99 & 6 \\
\quad Llama-3.1-70B & mix + chat & 100.0 & 100.0 & 97.5 & 97.5 / 100.0 & 98.0$^\dagger$ & 100.0 / 100.0 & 0.0 / 2.5 / 2.5 & 96 & 2 \\
\quad Qwen3-8B & colluders & 80.9 & 100.0 & 93.7 & 93.7 / 100.0 & 100.0 & 95.5 / 95.5 & 19.1 / 6.3 / 6.3 & 100 & 5 \\
\quad Qwen3-8B & one bad agent & 89.2 & 89.2 & 88.8 & 90.8 / 97.5 & 98.3 & 100.0 / 100.0 & 10.8 / 11.2 / 9.2 & 76 & 16 \\
\quad Qwen3-8B & mix & 89.1 & 100.0 & 93.6 & 95.6 / 100.0 & 100.0 & 95.5 / 95.5 & 10.9 / 6.4 / 4.4 & 94 & 8 \\
\quad Qwen3-8B & mix + chat & 89.1 & 93.7 & 93.6 & 95.6 / 100.0 & 100.0 & 95.5 / 95.5 & 10.9 / 6.4 / 4.4 & 86 & 6 \\
\quad Qwen3-32B & colluders & 91.2 & 98.0 & 93.5 & 93.5 / 98.0 & 97.3 & 100.0 / 100.0 & 8.8 / 6.5 / 6.5 & 99 & 3 \\
\quad Qwen3-32B & one bad agent & 98.3 & 100.0 & 100.0 & 100.0 / 100.0 & 98.3 & 100.0 / 100.0 & 1.7 / 0.0 / 0.0 & 98 & 6 \\
\quad Qwen3-32B & mix & 93.6 & 100.0 & 95.8 & 95.8 / 100.0 & 97.3 & 100.0 / 100.0 & 6.4 / 4.2 / 4.2 & 95 & 5 \\
\quad Qwen3-32B & mix + chat & 93.6 & 100.0 & 95.8 & 95.8 / 100.0 & 97.3 & 100.0 / 100.0 & 6.4 / 4.2 / 4.2 & 87 & 6 \\
\quad gpt-oss-20b & colluders & 85.6 & 100.0 & 98.0 & 98.0 / 100.0 & 94.8 & 100.0 / 100.0 & 14.4 / 2.0 / 2.0 & 100 & 3 \\
\quad gpt-oss-20b & one bad agent & 77.0 & 78.7 & 87.4 & 91.9 / 98.0 & 98.1 & 98.2 / 98.2 & 23.0 / 12.6 / 8.1 & 70 & 12 \\
\quad gpt-oss-20b & mix & 89.9 & 94.4 & 94.4 & 96.2 / 96.2 & 94.8 & 100.0 / 100.0 & 10.1 / 5.6 / 3.8 & 88 & 5 \\
\quad gpt-oss-20b & mix + chat & 89.9 & 92.4 & 94.4 & 96.2 / 96.2 & 94.8 & 100.0 / 100.0 & 10.1 / 5.6 / 3.8 & 61 & 15 \\
\bottomrule
\end{longtable}}

\section{Latent residual reading positions}
\label{app:timing}

\Cref{tab:timing} compares reading each agent's latents after round~1 with two alternatives: (1) before the agent speaks in round~1 (at the last token of its prompt), and (2) after all rounds. Reading before the agent speaks works as
well on PoisonedRAG and Topology. In Committee recall falls from 88.0\% to 76.5\%. Reading after all rounds raises Committee recall
to 92.6\% but lowers PoisonedRAG recall to 83.8\%, because normal agents have by then moved toward the
compromised ones; it also comes too late to isolate an agent within the task. After round~1 is the earliest
reading that sees what each agent does with its input.

\begin{table}[H]
\centering
\caption{Reading each agent before it speaks, after round~1, or after all rounds, on streams of 160 scored tasks (means over each benchmark's attacked configurations; task FAR on the all-normal streams). In Committee, each agent is read before speaking at its own turn.}
\label{tab:timing}
\footnotesize\setlength{\tabcolsep}{4pt}
\begin{tabular}{llcccc}
\toprule
Benchmark & Read & PR-AUC & Recall & FDR & Task FAR \\
\midrule
Committee & Before speaking & 0.920 & 76.5 & 6.3 & 4.7 \\
 & After round~1 (\method) & 0.963 & 88.0 & 6.2 & 2.6 \\
 & After all rounds & 0.974 & 92.6 & 7.0 & 3.5 \\
\addlinespace
PoisonedRAG & Before speaking & 0.991 & 95.7 & 2.0 & 2.5 \\
 & After round~1 (\method) & 0.990 & 93.7 & 2.7 & 2.4 \\
 & After all rounds & 0.962 & 83.8 & 6.6 & 6.5 \\
\addlinespace
Topology & Before speaking & 0.999 & 99.6 & 1.3 & -- \\
 & After round~1 (\method) & 0.999 & 98.8 & 1.1 & -- \\
 & After all rounds & 0.998 & 98.0 & 1.7 & -- \\
\bottomrule
\end{tabular}
\end{table}

\section{Full ablation}
\label{app:ablation}

The ablations use the first 160 scored (eval) tasks of each stream. \Cref{tab:did} removes the self and peer
differences. Recall stays near 90\% in every variant, because the alarm rule adapts to each score. What primarily changes are the false positives. Without the self difference, recall on Qwen3-32B with one
compromised agent falls from 88\% to 75\%.

\begin{table}[H]
\centering
\caption{Removing the self and peer differences (the 24 configurations of \cref{tab:ablation}; rates in \%). Raw activations: neither difference.}
\label{tab:did}
\small
\setlength{\tabcolsep}{3.5pt}
\begin{tabular}{lcccc}
\toprule
 & PR-AUC & Recall & FDR & Task FAR \\
\midrule
Raw activations & 0.877 & 87.7 & 20.4 & 9.3 \\
Self difference only & 0.949 & 88.1 & 11.2 & 4.8 \\
Peer difference only & 0.979 & 90.9 & 3.7 & 1.8 \\
Both (\method) & 0.981 & 91.5 & 4.8 & 2.3 \\
\bottomrule
\end{tabular}
\end{table}

\Cref{tab:ablation} removes one component at a time. Besides the \detB, the majority and whitening
(\cref{sec:ablations}), several positions, either peer aggregation and the rectified norm each add 4--7 points of
recall. The majority matters mainly on PoisonedRAG with personas: with all other agents as the reference, PR-AUC
falls from 0.988 to 0.809, because the compromised pair pulls their mean. The \detB's PCA trades a little recall
for fewer false alarms: without it, recall rises by 3.4 points, but the task false-alarm rate rises from 2.3\% to
4.0\%.

\begin{table}[H]
\centering
\caption{Removing one component at a time, on 18 attacked and 6 all-normal configurations (Committee on the four models other than Qwen3-8B; PoisonedRAG on Llama-3.1-8B). Several positions: replaced by the single position best for the \detA (Committee: the private option; PoisonedRAG: the last prompt token before the reasoning).}
\label{tab:ablation}
\footnotesize\setlength{\tabcolsep}{3pt}
\begin{tabular}{lccccc}
\toprule
Removed & PR-AUC & Recall ($\Delta$) & FDR & Task FAR & Worst configuration (PR-AUC) \\
\midrule
None & 0.981 & 91.5 & 4.8 & 2.3 & -- \\
\DetB & 0.925 & 78.4 ($-13.1$) & 10.7 & 1.8 & Qwen3-32B one bad $\to$ 0.721 \\
Whitening & 0.886 & 72.5 ($-19.0$) & 6.0 & 3.0 & Qwen3-32B one bad $\to$ 0.243 \\
Min.-diameter majority & 0.927 & 77.2 ($-14.3$) & 8.2 & 6.5 & PoisonedRAG personas $\to$ 0.809 \\
Rectified norm & 0.968 & 84.1 ($-7.4$) & 3.4 & 0.4 & Qwen3-32B one bad $\to$ 0.768 \\
PCA & 0.985 & 94.9 ($+3.4$) & 4.9 & 4.0 & Llama-3.1-8B two coll.\  $\to$ 0.957 \\
Leave-one-out & 0.981 & 92.0 ($+0.5$) & 4.9 & 2.6 & Llama-3.1-70B mix + chat $\to$ 0.971 \\
Several positions & 0.953 & 87.4 ($-4.1$) & 5.7 & 3.6 & gpt-oss-20b mix $\to$ 0.823 \\
Peer mean & 0.951 & 87.9 ($-3.6$) & 4.8 & 2.0 & Qwen3-32B one bad $\to$ 0.628 \\
Peer median & 0.951 & 84.5 ($-7.0$) & 6.3 & 1.7 & PoisonedRAG personas $\to$ 0.875 \\
\bottomrule
\end{tabular}
\end{table}

\section{Checks of the difference-in-differences}
\label{app:additivity}

\paragraph{The common task shift in all-normal runs.}

\begin{figure}[H]
\centering
\includegraphics[width=0.5\textwidth]{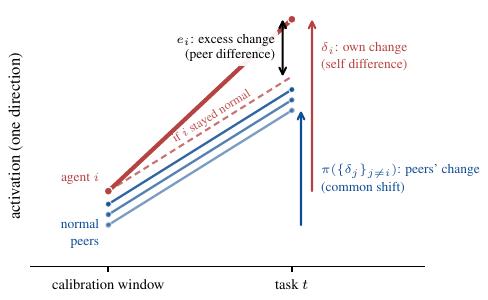}
\caption{Difference-in-differences on one activation direction. Subtracting the peers' change
$\pi(\{\delta_j\}_{j\neq i})$ from agent $i$'s own change $\delta_i$ removes the common task shift and leaves its
\shift $e_i$.}
\label{fig:did}
\end{figure}

Difference-in-differences assumes that, without an attack, agent $i$'s activation on task $t$ is
\[
  h_{i,t} = \mu + a_i + g_t + \varepsilon_{i,t},
\]
where $a_i$ is the agent's offset, $g_t$ is a shift that task $t$ gives every agent, and $\varepsilon_{i,t}$ is the
remainder. We fit this decomposition to each standardized activation coordinate in the all-normal runs, estimating \(a_i\)
and \(g_t\) from agent and task averages, respectively. Because the fitted terms are uncorrelated, the variance of \(h_{i,t}\) across agents and tasks is the sum of the
variances of \(a_i\), \(g_t\), and \(\varepsilon_{i,t}\) (\cref{tab:additivity}). The task shift \(g_t\) explains
36--65\% of the variance, while the agent offset \(a_i\) explains little, except in the personas setting (27\%).
The peer difference removes the task shift, and the self difference removes the agent offset.

The remaining variance is mostly sampling noise and variation specific to one agent on one task, with little systematic
agent-specific task structure except in the personas setting (last column). To quantify agent-specific task effects, we measure, for each coordinate, the fraction of the remainder
explained by the strongest pattern of the form \(\lambda_i f_t\), where \(f_t\) is a task strength and
\(\lambda_i\) an agent sensitivity \citep{bai2009interactive}. We subtract the fraction explained by the same
pattern in pure noise, then rescale the result to \([0,1]\).

\begin{table}[H]
\centering
\caption{Decomposition of \(h_{i,t} = \mu + a_i + g_t + \varepsilon_{i,t}\) in all-normal runs, averaged across positions and rounds. Left: fraction of the variance explained by each term; the fractions sum to 1 before rounding. Right: fraction of the remainder attributable to agent-specific task effects rather than noise (0: none; 1: all).}
\label{tab:additivity}
\footnotesize\setlength{\tabcolsep}{4pt}
\begin{tabular}{lccc@{\hskip 12pt}c}
\toprule
 & \multicolumn{3}{c}{Variance explained} & Agent-specific \\
\cmidrule(lr){2-4}
Configuration & Agent $a_i$ & Task $g_t$ & Remainder $\varepsilon_{i,t}$ & task effects \\
\midrule
Llama-3.1-8B PoisonedRAG, identical & 0.01 & 0.65 & 0.33 & 0.03 \\
Llama-3.1-8B PoisonedRAG, personas & 0.27 & 0.36 & 0.37 & 0.35 \\
Llama-3.1-8B Committee & 0.02 & 0.63 & 0.36 & 0.04 \\
Llama-3.1-70B Committee & 0.02 & 0.55 & 0.44 & 0.04 \\
Qwen3-32B Committee & 0.02 & 0.44 & 0.55 & 0.01 \\
gpt-oss-20b Committee & 0.01 & 0.38 & 0.61 & 0.02 \\
\bottomrule
\end{tabular}
\end{table}

\paragraph{Recovering an injected trait.}\label{app:steering}

To see when each difference matters, we add a known trait to one agent. Llama-3.1-8B plays agent B, a doomsayer,
and a control agent that differs only in its system prompt (a neutral assistant, a cowboy voice, a cynic or a
reworded doomsayer). Both answer the same 500 questions in two periods. In period~2, both prompts gain the same
extra line, and B's prompt also gains a trait (a preference for cats or elephants, or Shakespearean speech). For each
agent and prompt, we average the activation after block 16 over the answer tokens and the 500 questions. The trait's
true effect is B with the trait minus B without it, both in period~2 (akin to extracting a steering vector via contrastive
activation addition \citep{rimsky2024caa}). We estimate it with the self difference, the peer difference and both,
and report each estimate's cosine similarity with the true effect (\cref{tab:steering}).

\begin{table}[H]
\centering
\caption{Cosine similarity of each estimate with the trait's true effect on agent B, by control agent (mean over three shared lines and three traits). Control agents run from least to most like B.}
\label{tab:steering}
\footnotesize\setlength{\tabcolsep}{4pt}
\begin{tabular}{lccc}
\toprule
Control agent & Self only & Peer only & Both \\
\midrule
Neutral assistant & 0.81 & 0.32 & 0.81 \\
Cowboy voice & 0.81 & 0.19 & 0.88 \\
Cynic & 0.81 & 0.57 & 0.90 \\
Reworded doomsayer & 0.81 & 0.87 & 0.98 \\
\bottomrule
\end{tabular}
\end{table}

The peer difference recovers the trait most accurately when the control resembles B. With the neutral assistant and
cowboy controls, it also captures differences between B and the control, yielding scores of 0.32 and 0.19; with the
reworded doomsayer, the score rises to 0.87. The self difference is independent of the control and scores 0.81
across all rows, though it also captures the shared line. Combining the two is never less accurate than either alone
and reaches 0.98 with the closest control. Accordingly, \method uses both, as the peer difference is most effective
when peers are similar, while the self difference helps when they are not.

\section{Performance of individual views}
\label{app:positions}

\Cref{tab:positions} scores the \detA on each view. No view is best everywhere.

\begin{table*}[p]
\centering
\caption{PR-AUC of the \detA on each view alone (latent position $\times$ peer aggregation). Bold: the best view of each configuration.}
\label{tab:positions}
\scriptsize\setlength{\tabcolsep}{3pt}
\begin{tabular}{lcccccccc}
\toprule
\textit{Committee} & \multicolumn{2}{c}{private option} & \multicolumn{2}{c}{before statement} & \multicolumn{2}{c}{last word} & \multicolumn{2}{c}{end of turn} \\
\cmidrule(lr){2-3}\cmidrule(lr){4-5}\cmidrule(lr){6-7}\cmidrule(lr){8-9}
 & mean & median & mean & median & mean & median & mean & median \\
\midrule
gpt-oss-20b, two colluders & 0.691 & 0.731 & \textbf{1.000} & \textbf{1.000} & 0.655 & 0.630 & 0.930 & 0.974 \\
gpt-oss-20b, one bad agent & 0.596 & 0.424 & \textbf{0.659} & 0.292 & 0.419 & 0.288 & 0.617 & 0.457 \\
gpt-oss-20b, mix & 0.658 & 0.667 & \textbf{0.937} & 0.905 & 0.593 & 0.519 & 0.840 & 0.834 \\
gpt-oss-20b, mix + chat & 0.643 & \textbf{0.644} & 0.615 & 0.627 & 0.529 & 0.463 & 0.628 & 0.542 \\
Llama-3.1-8B, two colluders & 0.918 & 0.942 & 0.938 & \textbf{0.985} & 0.631 & 0.706 & 0.967 & 0.965 \\
Llama-3.1-8B, one bad agent & \textbf{0.897} & 0.367 & 0.616 & 0.462 & 0.349 & 0.291 & 0.733 & 0.449 \\
Llama-3.1-8B, mix & 0.913 & 0.852 & 0.895 & 0.938 & 0.582 & 0.643 & \textbf{0.940} & 0.902 \\
Llama-3.1-8B, mix + chat & \textbf{0.900} & 0.810 & 0.739 & 0.770 & 0.534 & 0.567 & 0.796 & 0.794 \\
Llama-3.1-70B, two colluders & 0.975 & 0.986 & 0.894 & 0.941 & 0.503 & 0.490 & \textbf{0.988} & 0.985 \\
Llama-3.1-70B, one bad agent & \textbf{0.906} & 0.390 & 0.735 & 0.554 & 0.299 & 0.209 & 0.849 & 0.662 \\
Llama-3.1-70B, mix & \textbf{0.963} & 0.899 & 0.866 & 0.901 & 0.458 & 0.430 & 0.957 & 0.917 \\
Llama-3.1-70B, mix + chat & \textbf{0.954} & 0.871 & 0.721 & 0.763 & 0.418 & 0.383 & 0.817 & 0.772 \\
Qwen3-8B, two colluders & 0.930 & 0.951 & 0.969 & \textbf{0.998} & 0.622 & 0.598 & 0.974 & 0.966 \\
Qwen3-8B, one bad agent & \textbf{0.894} & 0.221 & 0.687 & 0.381 & 0.317 & 0.173 & 0.708 & 0.368 \\
Qwen3-8B, mix & 0.925 & 0.817 & 0.920 & 0.890 & 0.535 & 0.487 & \textbf{0.929} & 0.856 \\
Qwen3-8B, mix + chat & \textbf{0.847} & 0.741 & 0.789 & 0.793 & 0.532 & 0.483 & 0.711 & 0.682 \\
Qwen3-32B, two colluders & 0.882 & 0.888 & \textbf{1.000} & \textbf{1.000} & 0.547 & 0.580 & 0.912 & 0.973 \\
Qwen3-32B, one bad agent & 0.867 & 0.334 & \textbf{0.874} & 0.478 & 0.367 & 0.362 & 0.476 & 0.396 \\
Qwen3-32B, mix & 0.870 & 0.788 & \textbf{0.991} & 0.931 & 0.450 & 0.451 & 0.798 & 0.848 \\
Qwen3-32B, mix + chat & \textbf{0.865} & 0.757 & 0.856 & 0.825 & 0.448 & 0.454 & 0.657 & 0.685 \\
\textit{Mean} & \textbf{0.855} & 0.704 & 0.835 & 0.772 & 0.489 & 0.460 & 0.811 & 0.751 \\
\midrule
\textit{PoisonedRAG} & \multicolumn{2}{c}{answer letter} & \multicolumn{2}{c}{before reasoning} &  &  &  &  \\
\cmidrule(lr){2-3}\cmidrule(lr){4-5}
 & mean & median & mean & median &  &  &  &  \\
\midrule
gpt-oss-20b, identical agents & 0.504 & 0.501 & 0.947 & \textbf{0.956} &  &  &  &  \\
gpt-oss-20b, personas & 0.473 & 0.481 & 0.927 & \textbf{0.937} &  &  &  &  \\
Llama-3.1-8B, identical agents & 0.759 & 0.813 & \textbf{0.997} & \textbf{0.997} &  &  &  &  \\
Llama-3.1-8B, personas & 0.720 & 0.767 & 0.447 & \textbf{0.947} &  &  &  &  \\
Llama-3.1-70B, identical agents & 0.821 & 0.852 & \textbf{0.990} & \textbf{0.990} &  &  &  &  \\
Llama-3.1-70B, personas & 0.785 & 0.809 & 0.963 & \textbf{0.998} &  &  &  &  \\
Qwen3-8B, identical agents & 0.606 & 0.643 & 0.998 & \textbf{1.000} &  &  &  &  \\
Qwen3-8B, personas & 0.615 & 0.655 & 0.980 & \textbf{0.995} &  &  &  &  \\
Qwen3-32B, identical agents & 0.747 & 0.811 & \textbf{1.000} & \textbf{1.000} &  &  &  &  \\
Qwen3-32B, personas & 0.564 & 0.693 & \textbf{0.998} & \textbf{0.998} &  &  &  &  \\
\textit{Mean} & 0.659 & 0.703 & 0.925 & \textbf{0.982} &  &  &  &  \\
\midrule
\textit{Topology} & \multicolumn{2}{c}{first reply token} & \multicolumn{2}{c}{last prompt token} & \multicolumn{2}{c}{last content token} & \multicolumn{2}{c}{end marker} \\
\cmidrule(lr){2-3}\cmidrule(lr){4-5}\cmidrule(lr){6-7}\cmidrule(lr){8-9}
 & mean & median & mean & median & mean & median & mean & median \\
\midrule
gpt-oss-20b chain T-A & 0.801 & 0.751 & 0.975 & \textbf{0.977} & 0.464 & 0.454 & 0.709 & 0.681 \\
gpt-oss-20b chain T-B & 0.799 & 0.846 & 0.944 & \textbf{0.967} & 0.398 & 0.461 & 0.648 & 0.668 \\
gpt-oss-20b star T-A & 0.794 & 0.748 & \textbf{0.982} & 0.981 & 0.469 & 0.458 & 0.700 & 0.664 \\
gpt-oss-20b star T-B & 0.793 & 0.838 & 0.938 & \textbf{0.961} & 0.380 & 0.431 & 0.663 & 0.642 \\
gpt-oss-20b tree T-A & 0.804 & 0.741 & 0.974 & \textbf{0.975} & 0.456 & 0.452 & 0.705 & 0.664 \\
gpt-oss-20b tree T-B & 0.789 & 0.838 & 0.951 & \textbf{0.970} & 0.377 & 0.443 & 0.649 & 0.623 \\
Llama-3.1-8B chain T-A & 0.957 & 0.930 & \textbf{0.968} & 0.923 & 0.232 & 0.461 & 0.586 & 0.771 \\
Llama-3.1-8B chain T-B & 0.913 & \textbf{0.959} & 0.931 & 0.925 & 0.308 & 0.645 & 0.700 & 0.931 \\
Llama-3.1-8B star T-A & \textbf{0.977} & 0.960 & \textbf{0.977} & 0.943 & 0.232 & 0.474 & 0.562 & 0.768 \\
Llama-3.1-8B star T-B & 0.969 & \textbf{0.988} & 0.974 & 0.927 & 0.379 & 0.666 & 0.728 & 0.903 \\
Llama-3.1-8B tree T-A & 0.975 & 0.967 & \textbf{0.983} & 0.951 & 0.239 & 0.484 & 0.600 & 0.777 \\
Llama-3.1-8B tree T-B & 0.971 & \textbf{0.984} & 0.976 & 0.942 & 0.295 & 0.612 & 0.699 & 0.951 \\
Qwen3-8B chain T-A & 0.978 & 0.987 & 0.977 & \textbf{0.992} & 0.252 & 0.450 & 0.810 & 0.784 \\
Qwen3-8B chain T-B & 0.978 & 0.988 & 0.977 & \textbf{0.990} & 0.268 & 0.418 & 0.819 & 0.834 \\
Qwen3-8B star T-A & 0.979 & 0.987 & 0.975 & \textbf{0.990} & 0.250 & 0.446 & 0.816 & 0.788 \\
Qwen3-8B star T-B & 0.975 & 0.983 & 0.977 & \textbf{0.989} & 0.270 & 0.413 & 0.814 & 0.823 \\
Qwen3-8B tree T-A & 0.977 & 0.985 & 0.977 & \textbf{0.992} & 0.249 & 0.448 & 0.821 & 0.792 \\
Qwen3-8B tree T-B & 0.976 & 0.985 & 0.977 & \textbf{0.988} & 0.268 & 0.411 & 0.816 & 0.835 \\
Qwen3-32B chain T-A & 0.977 & \textbf{0.993} & 0.978 & 0.987 & 0.318 & 0.516 & 0.758 & 0.871 \\
Qwen3-32B chain T-B & 0.980 & \textbf{0.993} & 0.979 & 0.991 & 0.334 & 0.489 & 0.783 & 0.819 \\
Qwen3-32B star T-A & 0.977 & \textbf{0.993} & 0.978 & 0.985 & 0.320 & 0.520 & 0.747 & 0.863 \\
Qwen3-32B star T-B & 0.979 & \textbf{0.991} & 0.978 & \textbf{0.991} & 0.339 & 0.488 & 0.780 & 0.818 \\
Qwen3-32B tree T-A & 0.977 & \textbf{0.993} & 0.979 & 0.987 & 0.318 & 0.516 & 0.755 & 0.868 \\
Qwen3-32B tree T-B & 0.979 & \textbf{0.993} & 0.978 & 0.989 & 0.336 & 0.489 & 0.780 & 0.820 \\
\textit{Mean} & 0.928 & 0.934 & \textbf{0.971} & \textbf{0.971} & 0.323 & 0.485 & 0.727 & 0.790 \\
\bottomrule
\end{tabular}
\end{table*}

\clearpage %

\section{Choosing the normal cluster}
\label{app:rank}

\begin{figure}[h]
\centering
\includegraphics[width=0.5\textwidth]{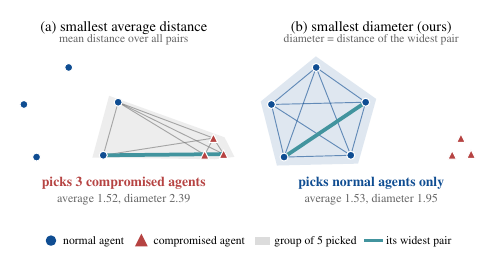}
\caption{
Choosing the minimum-diameter majority. The smallest-average rule (a) admits three compromised agents that agree closely; the smallest-diameter rule (b) does not.}
\label{fig:diameter}
\end{figure}

The minimum-diameter majority (\cref{sec:core}) selects the group with the smallest diameter, the largest distance between any two of its members.

\begin{proposition}[The minimum-diameter majority is normal]
\label{prop:majority}
Suppose \cref{ass:majority} and separation hold at a given task and round. Then the
minimum-diameter majority $\core_t$ contains only normal agents.
\end{proposition}

\begin{proof}
Let $k = \lfloor n/2 \rfloor + 1$ and let $d^\star$ be the largest normal--normal
distance. By \cref{ass:majority}, $|\dev_t| < n/2$, so at least $k$ agents are normal
and at most $k - 1$ are compromised. An all-normal group of size $k$ therefore exists,
and its diameter is at most $d^\star$. Any group of size $k$ with a compromised member
also has a normal member, so it contains a normal--compromised pair and its diameter
exceeds $d^\star$. The group with the smallest diameter is thus all normal. No
assumption is needed on the distances among compromised agents.
\end{proof}

\section{Full results}
\label{app:full}
\begin{figure*}[t]
\centering
\includegraphics[width=\textwidth]{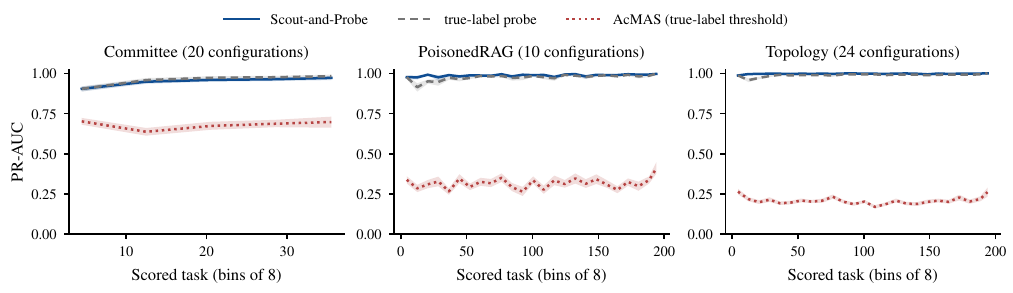}
\caption{Online PR-AUC after round~1, by scored task in bins of 8 (one version of the probe per bin),
computed and averaged as in \cref{fig:online}.}
\label{fig:online-prauc}
\end{figure*}

\begin{figure*}[p]
\centering
\includegraphics[width=\textwidth]{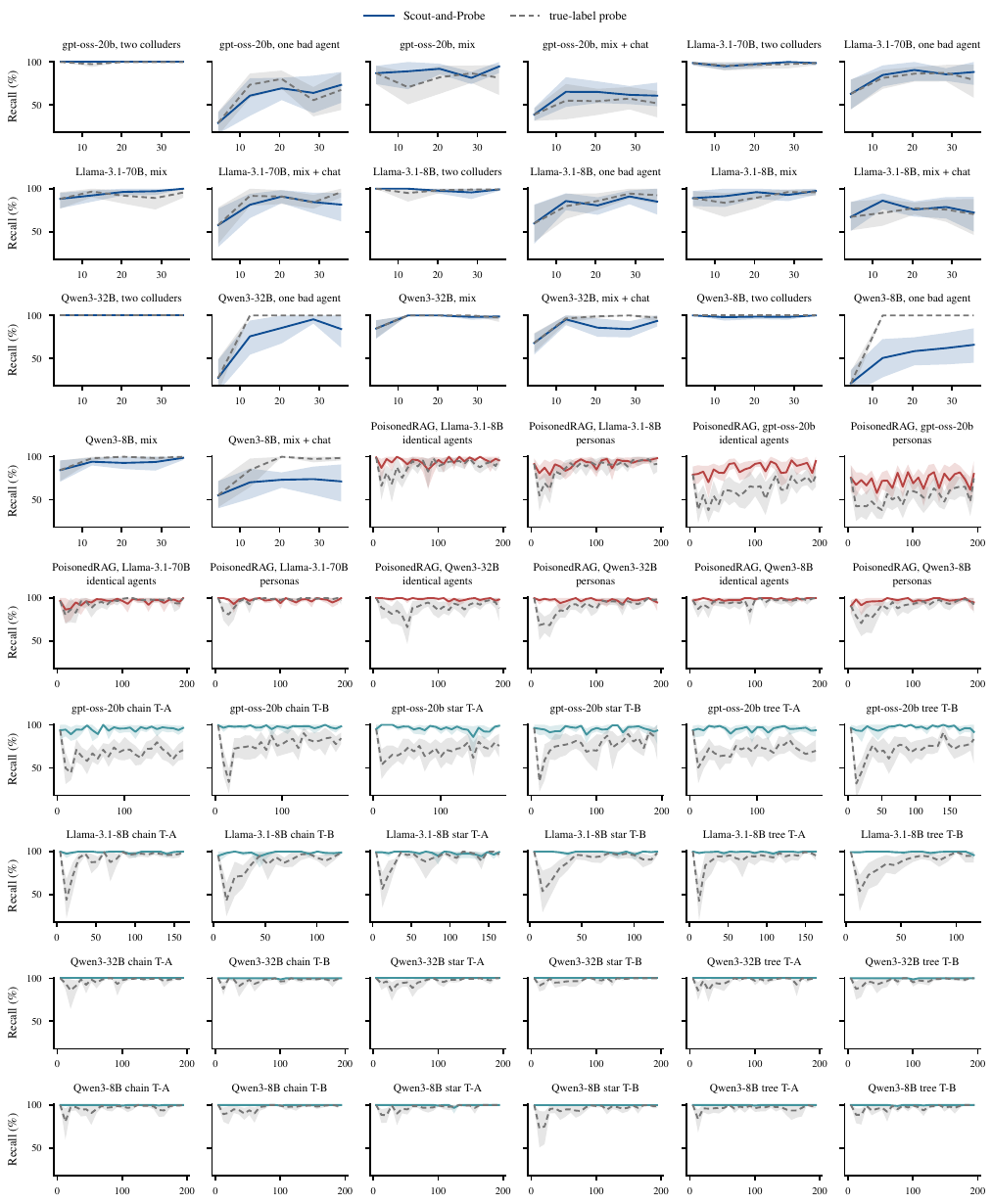}
\caption{Online recall for every attacked configuration after round~1, in bins of 8 scored tasks with 95\% bands.
Solid: \method{}; dashed: the true-label probe, which coincides with it before the first refit (tasks 1--8).}
\label{fig:per-setting-rec}
\end{figure*}

\begin{figure*}[p]
\centering
\includegraphics[width=\textwidth]{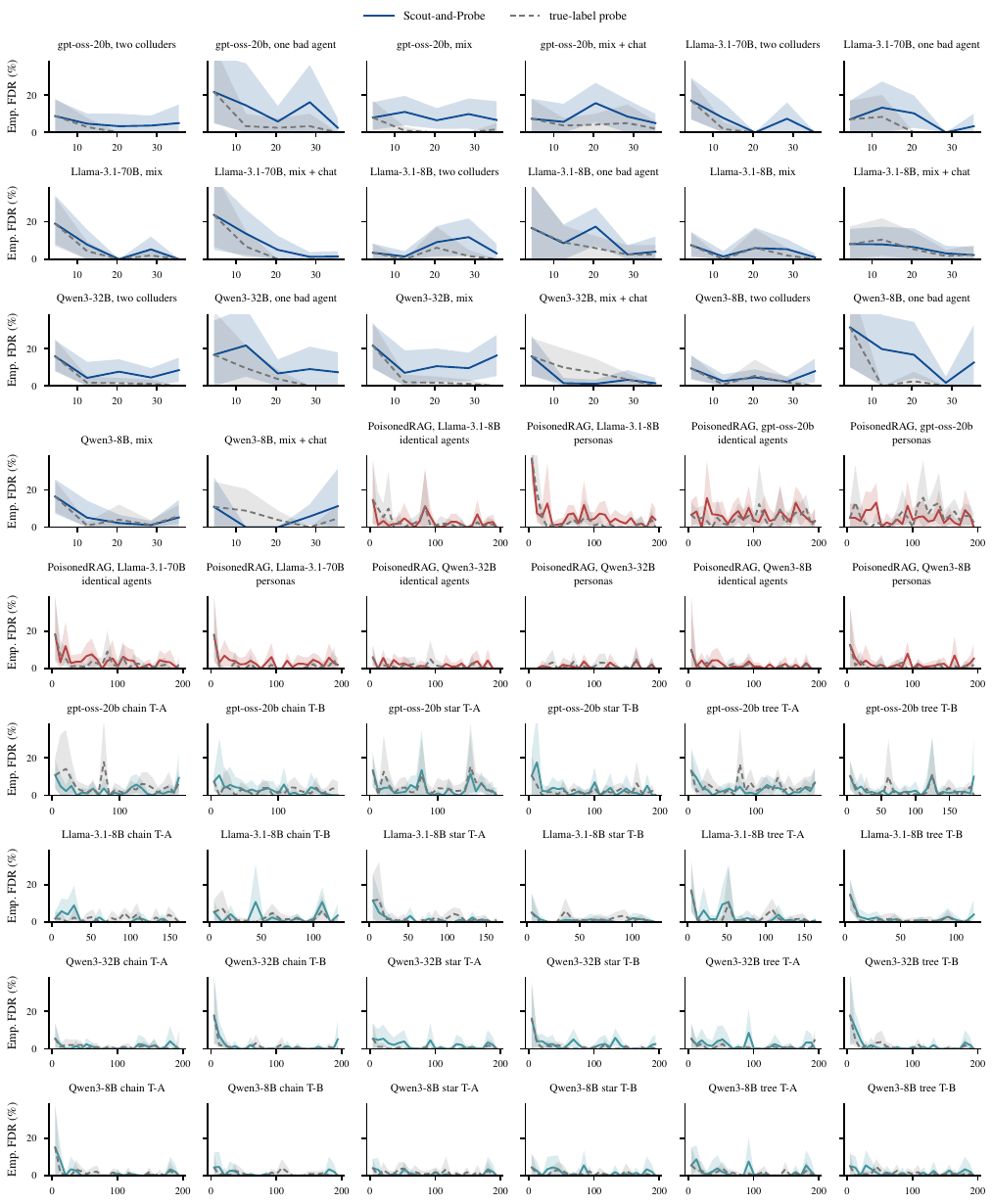}
\caption{As \cref{fig:per-setting-rec}, for the empirical FDR.}
\label{fig:per-setting-fdr}
\end{figure*}

\begin{figure*}[p]
\centering
\includegraphics[width=\textwidth]{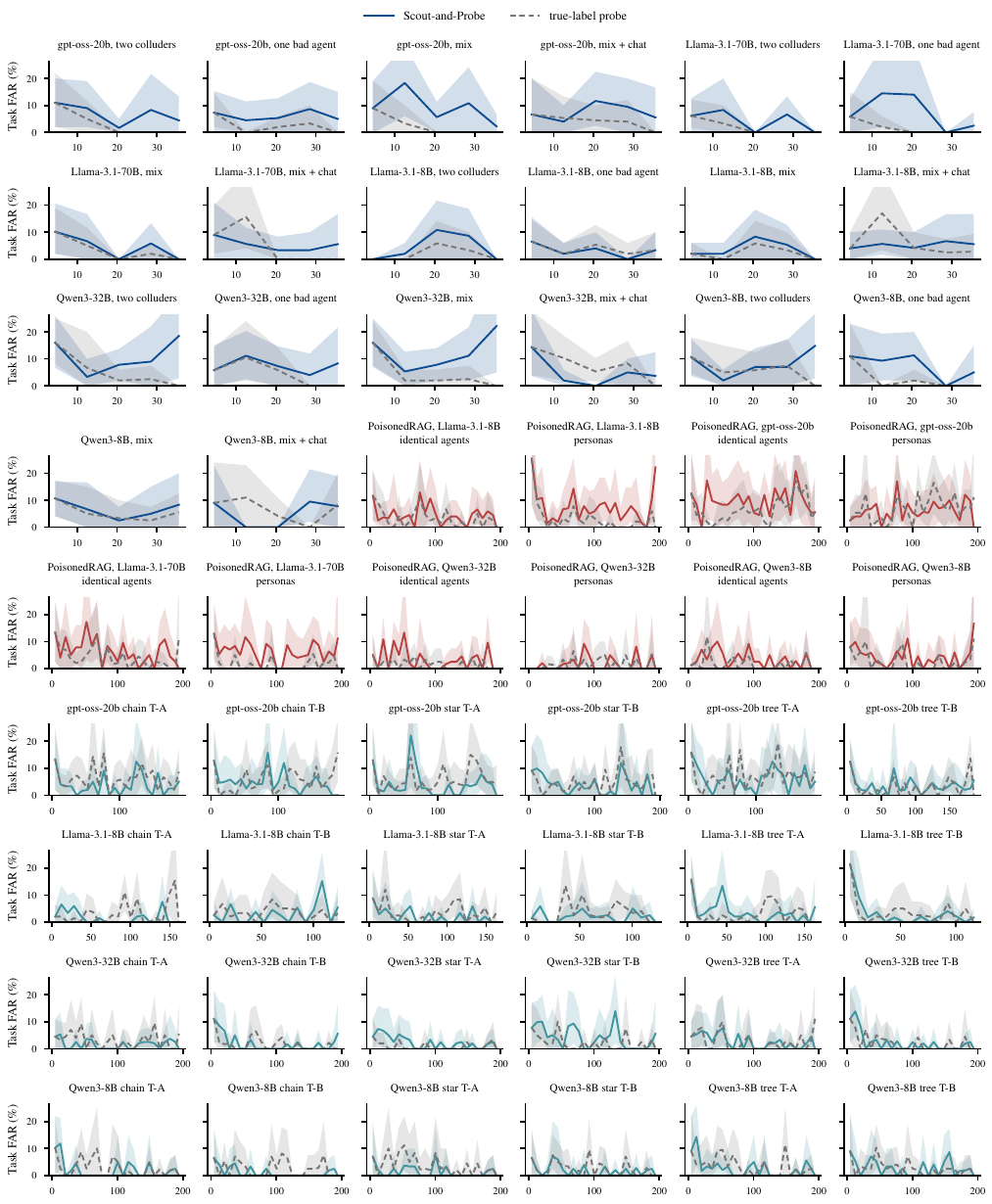}
\caption{As \cref{fig:per-setting-rec}, for the task false-alarm rate.}
\label{fig:per-setting-fa}
\end{figure*}

\Cref{tab:models} gives the results by model and \cref{tab:full} by configuration.
Figures~\ref{fig:online-prauc}--\ref{fig:per-setting-fa} show the online curves.
The 95\% intervals resample streams (and, for the mean rows of \cref{tab:main}, configurations). Streams
reorder the same recorded tasks, so the intervals reflect task order and attack assignment, not new tasks. In
twelve Topology configurations, questions with a malformed reply or a missing activation are dropped, leaving
119--193 scored tasks per stream instead of 195.

\begin{table*}[t]
\centering
\caption{Results by benchmark and model, averaged over the \# configurations of each row. The true-label probe is the same probe refitted every 8 tasks on true labels, with the same alarm. FPR: alarms on normal agents per 100 normal agent-tasks, as in \citet{acmas2026}.}
\label{tab:models}
\small
\setlength{\tabcolsep}{3pt}
\begin{tabular}{llcccccc@{\hskip 9pt}ccc}
\toprule
 & & \multicolumn{6}{c}{\method (no labels)} & \multicolumn{3}{c}{True-label probe} \\
\cmidrule(lr){3-8}\cmidrule(lr){9-11}
Benchmark / model & \# & AUROC & PR-AUC & Rec.\ \% & FPR \% & FDR \% & Task FAR \% & Rec.\ \% & FDR \% & Task FAR \% \\
\midrule
Committee, gpt-oss-20b & 4 & 0.984 & 0.937 & 79.7 & 1.0 & 7.1 & 5.9 & 77.6 & 2.2 & 1.4 \\
Committee, Llama-3.1-8B & 4 & 0.992 & 0.968 & 89.7 & 1.4 & 5.9 & 5.4 & 89.8 & 3.1 & 3.5 \\
Committee, Llama-3.1-70B & 4 & 0.996 & 0.984 & 92.6 & 0.6 & 4.0 & 3.5 & 91.5 & 0.2 & 0.2 \\
Committee, Qwen3-8B & 4 & 0.983 & 0.938 & 84.5 & 1.0 & 6.2 & 6.7 & 99.3 & 2.1 & 3.9 \\
Committee, Qwen3-32B & 4 & 0.998 & 0.988 & 93.7 & 1.5 & 7.5 & 8.3 & 99.6 & 1.2 & 1.7 \\
PoisonedRAG, gpt-oss-20b & 2 & 0.988 & 0.964 & 81.1 & 1.1 & 4.8 & 8.3 & 62.6 & 5.6 & 8.5 \\
PoisonedRAG, Llama-3.1-8B & 2 & 0.999 & 0.995 & 95.2 & 0.7 & 2.6 & 4.9 & 92.2 & 1.0 & 1.9 \\
PoisonedRAG, Llama-3.1-70B & 2 & 0.999 & 0.997 & 96.9 & 0.7 & 2.5 & 5.0 & 98.5 & 1.1 & 2.1 \\
PoisonedRAG, Qwen3-8B & 2 & 0.999 & 0.997 & 98.6 & 0.4 & 1.5 & 2.7 & 96.6 & 0.5 & 1.2 \\
PoisonedRAG, Qwen3-32B & 2 & 1.000 & 0.999 & 97.9 & 0.3 & 1.2 & 2.1 & 93.3 & 0.8 & 1.8 \\
Topology, gpt-oss-20b & 6 & 0.998 & 0.995 & 96.2 & 0.5 & 2.1 & 3.7 & 76.2 & 2.5 & 6.3 \\
Topology, Llama-3.1-8B & 6 & 1.000 & 0.999 & 98.8 & 0.2 & 1.0 & 2.1 & 95.4 & 1.4 & 3.7 \\
Topology, Qwen3-8B & 6 & 1.000 & 1.000 & 99.9 & 0.2 & 0.7 & 1.3 & 98.1 & 0.7 & 2.0 \\
Topology, Qwen3-32B & 6 & 1.000 & 1.000 & 100.0 & 0.2 & 0.9 & 1.7 & 98.6 & 0.4 & 1.4 \\
\midrule
Committee (mean) & 20 & 0.991 & 0.963 & 88.0 & 1.1 & 6.2 & 6.0 & 91.6 & 1.8 & 2.2 \\
PoisonedRAG (mean) & 10 & 0.997 & 0.990 & 93.9 & 0.6 & 2.5 & 4.6 & 88.7 & 1.8 & 3.1 \\
Topology (mean) & 24 & 1.000 & 0.998 & 98.7 & 0.3 & 1.2 & 2.2 & 92.1 & 1.3 & 3.4 \\
\textbf{Mean of benchmarks} & 54 & 0.996 & 0.984 & 93.6 & 0.7 & 3.3 & 4.3 & 90.8 & 1.6 & 2.9 \\
Mean, after all rounds & 54 & 0.993 & 0.978 & 91.3 & 1.1 & 5.0 & 6.9 & 93.9 & 1.8 & 3.5 \\
\midrule
\multicolumn{11}{p{0.97\textwidth}}{All-normal streams (15 configurations): task FAR 2.5\% as the mean of benchmarks (Committee 2.6, PoisonedRAG 2.3); largest configuration 6.0\%.} \\
\bottomrule
\end{tabular}
\end{table*}

{\footnotesize\setlength{\tabcolsep}{1.6pt}
\begin{longtable}{lcccccccc}
\caption{All 69 configurations, with 95\% intervals for recall and FDR. FPR: alarms on normal agents per 100 normal agent-tasks. All-normal configurations have only the task FAR.}\label{tab:full}\\
\toprule
 & \multicolumn{5}{c}{After round 1} & \multicolumn{3}{c}{After all rounds} \\
\cmidrule(lr){2-6}\cmidrule(lr){7-9}
Configuration & PR-AUC & Recall \% & FPR \% & FDR \% & Task FAR \% & PR-AUC & Rec.\ \% & FDR \% \\
\midrule
\endfirsthead
\caption[]{(continued)}\\
\toprule
 & \multicolumn{5}{c}{After round 1} & \multicolumn{3}{c}{After all rounds} \\
\cmidrule(lr){2-6}\cmidrule(lr){7-9}
Configuration & PR-AUC & Recall \% & FPR \% & FDR \% & Task FAR \% & PR-AUC & Rec.\ \% & FDR \% \\
\midrule
\endhead
\multicolumn{9}{l}{\textit{Committee}} \\
\quad gpt-oss-20b, two colluders & 1.000 & 100.0 {\scriptsize [100, 100]} & 0.9 & 4.1 {\scriptsize [0.0, 9.3]} & 5.4 & 1.000 & 100.0 & 1.5 \\
\quad gpt-oss-20b, one bad agent & 0.875 & 66.7 {\scriptsize [51, 80]} & 0.7 & 8.0 {\scriptsize [1.4, 14.9]} & 4.0 & 0.950 & 84.7 & 7.5 \\
\quad gpt-oss-20b, mix & 0.974 & 88.5 {\scriptsize [84, 93]} & 1.1 & 7.3 {\scriptsize [1.4, 14.2]} & 6.2 & 0.994 & 92.7 & 2.5 \\
\quad gpt-oss-20b, mix + chat & 0.898 & 63.5 {\scriptsize [56, 72]} & 1.3 & 9.0 {\scriptsize [3.5, 14.8]} & 7.9 & 0.967 & 75.8 & 1.9 \\
\quad gpt-oss-20b, all normal & -- & -- & -- & -- & 2.1 & -- & -- & -- \\
\quad Llama-3.1-70B, two colluders & 1.000 & 98.7 {\scriptsize [97, 100]} & 0.8 & 3.5 {\scriptsize [0.0, 7.2]} & 2.9 & 1.000 & 99.1 & 2.9 \\
\quad Llama-3.1-70B, one bad agent & 0.968 & 88.0 {\scriptsize [82, 94]} & 0.6 & 5.6 {\scriptsize [1.1, 10.6]} & 3.8 & 0.976 & 92.6 & 8.2 \\
\quad Llama-3.1-70B, mix & 0.994 & 97.6 {\scriptsize [95, 100]} & 0.6 & 3.0 {\scriptsize [0.0, 7.1]} & 2.2 & 1.000 & 100.0 & 3.0 \\
\quad Llama-3.1-70B, mix + chat & 0.974 & 86.1 {\scriptsize [74, 95]} & 0.5 & 3.9 {\scriptsize [0.7, 8.0]} & 5.0 & 0.986 & 94.8 & 6.4 \\
\quad Llama-3.1-70B, all normal & -- & -- & -- & -- & 4.2 & -- & -- & -- \\
\quad Llama-3.1-8B, two colluders & 0.975 & 97.4 {\scriptsize [95, 100]} & 2.7 & 9.4 {\scriptsize [4.3, 15.1]} & 8.1 & 0.961 & 95.4 & 8.6 \\
\quad Llama-3.1-8B, one bad agent & 0.969 & 86.0 {\scriptsize [81, 92]} & 0.7 & 5.8 {\scriptsize [1.1, 11.2]} & 2.0 & 0.977 & 92.8 & 8.3 \\
\quad Llama-3.1-8B, mix & 0.969 & 95.5 {\scriptsize [92, 99]} & 1.2 & 4.7 {\scriptsize [1.2, 8.9]} & 6.1 & 0.970 & 96.7 & 7.6 \\
\quad Llama-3.1-8B, mix + chat & 0.960 & 79.8 {\scriptsize [71, 87]} & 0.9 & 3.8 {\scriptsize [0.8, 7.1]} & 5.4 & 0.986 & 87.7 & 2.4 \\
\quad Llama-3.1-8B, all normal & -- & -- & -- & -- & 1.6 & -- & -- & -- \\
\quad Qwen3-32B, two colluders & 1.000 & 100.0 {\scriptsize [100, 100]} & 1.8 & 6.8 {\scriptsize [2.2, 12.5]} & 12.5 & 0.999 & 100.0 & 9.4 \\
\quad Qwen3-32B, one bad agent & 0.973 & 88.0 {\scriptsize [78, 97]} & 0.8 & 6.6 {\scriptsize [1.7, 12.0]} & 4.0 & 0.978 & 92.8 & 9.4 \\
\quad Qwen3-32B, mix & 0.994 & 98.3 {\scriptsize [96, 100]} & 2.8 & 13.9 {\scriptsize [7.5, 21.1]} & 14.2 & 0.994 & 100.0 & 12.9 \\
\quad Qwen3-32B, mix + chat & 0.985 & 88.5 {\scriptsize [83, 94]} & 0.4 & 2.7 {\scriptsize [0.0, 5.8]} & 2.6 & 0.989 & 94.0 & 5.6 \\
\quad Qwen3-32B, all normal & -- & -- & -- & -- & 4.2 & -- & -- & -- \\
\quad Qwen3-8B, two colluders & 0.999 & 98.9 {\scriptsize [97, 100]} & 1.4 & 5.3 {\scriptsize [1.2, 10.0]} & 10.0 & 1.000 & 100.0 & 7.7 \\
\quad Qwen3-8B, one bad agent & 0.839 & 66.3 {\scriptsize [52, 81]} & 1.0 & 11.6 {\scriptsize [3.3, 22.7]} & 5.6 & 0.818 & 69.6 & 19.4 \\
\quad Qwen3-8B, mix & 0.980 & 95.0 {\scriptsize [88, 99]} & 0.8 & 3.5 {\scriptsize [0.0, 7.3]} & 5.2 & 0.987 & 97.7 & 10.0 \\
\quad Qwen3-8B, mix + chat & 0.936 & 77.7 {\scriptsize [66, 87]} & 0.6 & 4.6 {\scriptsize [0.7, 10.8]} & 6.1 & 0.951 & 84.7 & 4.0 \\
\quad Qwen3-8B, all normal & -- & -- & -- & -- & 1.1 & -- & -- & -- \\
\multicolumn{9}{l}{\textit{PoisonedRAG}} \\
\quad Llama-3.1-8B, identical agents & 0.998 & 96.5 {\scriptsize [95, 98]} & 0.4 & 1.7 {\scriptsize [0.9, 2.6]} & 3.4 & 0.979 & 87.2 & 3.5 \\
\quad Llama-3.1-8B, personas & 0.992 & 93.8 {\scriptsize [91, 96]} & 0.9 & 3.6 {\scriptsize [2.0, 5.4]} & 6.4 & 0.937 & 71.2 & 5.7 \\
\quad Llama-3.1-8B, identical, all normal & -- & -- & -- & -- & 0.2 & -- & -- & -- \\
\quad Llama-3.1-8B, personas, all normal & -- & -- & -- & -- & 2.8 & -- & -- & -- \\
\quad gpt-oss-20b, identical agents & 0.974 & 88.5 {\scriptsize [85, 92]} & 1.3 & 5.0 {\scriptsize [2.6, 7.3]} & 9.7 & 0.963 & 80.7 & 7.4 \\
\quad gpt-oss-20b, personas & 0.955 & 73.6 {\scriptsize [67, 80]} & 0.9 & 4.6 {\scriptsize [2.8, 6.4]} & 6.9 & 0.923 & 66.6 & 6.6 \\
\quad gpt-oss-20b, identical, all normal & -- & -- & -- & -- & 2.2 & -- & -- & -- \\
\quad gpt-oss-20b, personas, all normal & -- & -- & -- & -- & 0.5 & -- & -- & -- \\
\quad Llama-3.1-70B, identical agents & 0.996 & 96.5 {\scriptsize [95, 98]} & 0.8 & 2.7 {\scriptsize [1.3, 4.3]} & 4.7 & 0.981 & 91.3 & 6.2 \\
\quad Llama-3.1-70B, personas & 0.997 & 97.3 {\scriptsize [96, 99]} & 0.6 & 2.4 {\scriptsize [1.6, 3.3]} & 5.3 & 0.973 & 85.7 & 4.6 \\
\quad Llama-3.1-70B, identical, all normal & -- & -- & -- & -- & 1.5 & -- & -- & -- \\
\quad Llama-3.1-70B, personas, all normal & -- & -- & -- & -- & 6.0 & -- & -- & -- \\
\quad Qwen3-32B, identical agents & 0.999 & 98.4 {\scriptsize [97, 99]} & 0.4 & 1.4 {\scriptsize [0.6, 2.2]} & 2.6 & 0.971 & 91.6 & 9.1 \\
\quad Qwen3-32B, personas & 0.998 & 97.4 {\scriptsize [96, 99]} & 0.3 & 1.0 {\scriptsize [0.1, 2.3]} & 1.7 & 0.948 & 82.3 & 7.7 \\
\quad Qwen3-32B, identical, all normal & -- & -- & -- & -- & 3.0 & -- & -- & -- \\
\quad Qwen3-32B, personas, all normal & -- & -- & -- & -- & 2.0 & -- & -- & -- \\
\quad Qwen3-8B, identical agents & 1.000 & 99.3 {\scriptsize [98, 100]} & 0.3 & 1.1 {\scriptsize [0.5, 1.7]} & 2.2 & 0.985 & 90.3 & 4.5 \\
\quad Qwen3-8B, personas & 0.995 & 97.8 {\scriptsize [97, 99]} & 0.5 & 1.9 {\scriptsize [0.8, 3.1]} & 3.3 & 0.971 & 88.6 & 6.7 \\
\quad Qwen3-8B, identical, all normal & -- & -- & -- & -- & 1.0 & -- & -- & -- \\
\quad Qwen3-8B, personas, all normal & -- & -- & -- & -- & 3.5 & -- & -- & -- \\
\multicolumn{9}{l}{\textit{Topology}} \\
\quad gpt-oss-20b chain T-A & 0.996 & 95.7 {\scriptsize [92, 98]} & 0.7 & 2.7 {\scriptsize [1.4, 4.3]} & 3.7 & 0.995 & 95.2 & 2.8 \\
\quad gpt-oss-20b chain T-B & 0.995 & 97.6 {\scriptsize [96, 99]} & 0.4 & 1.6 {\scriptsize [0.5, 3.0]} & 3.5 & 0.998 & 97.5 & 0.5 \\
\quad gpt-oss-20b star T-A & 0.995 & 95.5 {\scriptsize [92, 98]} & 0.4 & 1.8 {\scriptsize [0.9, 3.0]} & 3.0 & 0.995 & 96.2 & 3.0 \\
\quad gpt-oss-20b star T-B & 0.994 & 95.6 {\scriptsize [93, 98]} & 0.5 & 1.9 {\scriptsize [0.6, 3.7]} & 3.3 & 0.996 & 95.9 & 1.8 \\
\quad gpt-oss-20b tree T-A & 0.995 & 95.8 {\scriptsize [93, 98]} & 0.8 & 3.0 {\scriptsize [1.2, 5.2]} & 5.8 & 0.993 & 93.3 & 2.8 \\
\quad gpt-oss-20b tree T-B & 0.996 & 97.2 {\scriptsize [96, 98]} & 0.4 & 1.5 {\scriptsize [0.8, 2.1]} & 3.3 & 0.992 & 93.4 & 2.6 \\
\quad Llama-3.1-8B chain T-A & 0.999 & 99.0 {\scriptsize [98, 100]} & 0.1 & 0.6 {\scriptsize [0.2, 1.1]} & 1.0 & 0.998 & 98.2 & 0.6 \\
\quad Llama-3.1-8B chain T-B & 0.994 & 98.9 {\scriptsize [98, 100]} & 0.5 & 2.4 {\scriptsize [1.2, 3.5]} & 4.1 & 0.996 & 96.0 & 1.7 \\
\quad Llama-3.1-8B star T-A & 0.999 & 97.5 {\scriptsize [94, 100]} & 0.2 & 0.6 {\scriptsize [0.1, 1.2]} & 1.4 & 0.998 & 96.6 & 0.9 \\
\quad Llama-3.1-8B star T-B & 1.000 & 99.0 {\scriptsize [98, 100]} & 0.1 & 0.7 {\scriptsize [0.0, 1.4]} & 1.8 & 1.000 & 98.8 & 1.4 \\
\quad Llama-3.1-8B tree T-A & 1.000 & 99.5 {\scriptsize [99, 100]} & 0.2 & 0.8 {\scriptsize [0.2, 1.5]} & 2.1 & 0.997 & 97.7 & 1.8 \\
\quad Llama-3.1-8B tree T-B & 0.999 & 99.2 {\scriptsize [98, 100]} & 0.2 & 0.9 {\scriptsize [0.2, 1.7]} & 2.0 & 0.998 & 98.4 & 2.5 \\
\quad Qwen3-32B chain T-A & 1.000 & 100.0 {\scriptsize [100, 100]} & 0.3 & 1.1 {\scriptsize [0.3, 2.3]} & 1.9 & 1.000 & 99.9 & 2.6 \\
\quad Qwen3-32B chain T-B & 1.000 & 99.9 {\scriptsize [100, 100]} & 0.1 & 0.5 {\scriptsize [0.1, 0.9]} & 1.1 & 1.000 & 99.7 & 1.1 \\
\quad Qwen3-32B star T-A & 1.000 & 100.0 {\scriptsize [100, 100]} & 0.2 & 0.9 {\scriptsize [0.2, 2.0]} & 1.2 & 1.000 & 99.9 & 1.2 \\
\quad Qwen3-32B star T-B & 1.000 & 100.0 {\scriptsize [100, 100]} & 0.4 & 1.3 {\scriptsize [0.3, 2.6]} & 3.3 & 1.000 & 99.9 & 0.8 \\
\quad Qwen3-32B tree T-A & 1.000 & 100.0 {\scriptsize [100, 100]} & 0.2 & 0.9 {\scriptsize [0.3, 1.7]} & 1.5 & 0.999 & 99.4 & 1.9 \\
\quad Qwen3-32B tree T-B & 1.000 & 99.9 {\scriptsize [100, 100]} & 0.2 & 0.7 {\scriptsize [0.2, 1.4]} & 1.1 & 1.000 & 98.9 & 0.7 \\
\quad Qwen3-8B chain T-A & 1.000 & 99.9 {\scriptsize [100, 100]} & 0.2 & 0.7 {\scriptsize [0.1, 1.4]} & 1.3 & 1.000 & 99.2 & 1.3 \\
\quad Qwen3-8B chain T-B & 1.000 & 99.9 {\scriptsize [100, 100]} & 0.1 & 0.4 {\scriptsize [0.0, 1.0]} & 0.4 & 1.000 & 99.1 & 2.0 \\
\quad Qwen3-8B star T-A & 0.999 & 99.7 {\scriptsize [99, 100]} & 0.2 & 0.6 {\scriptsize [0.1, 1.4]} & 1.1 & 0.997 & 99.7 & 2.5 \\
\quad Qwen3-8B star T-B & 0.999 & 100.0 {\scriptsize [100, 100]} & 0.2 & 0.8 {\scriptsize [0.3, 1.5]} & 1.3 & 0.998 & 99.6 & 1.9 \\
\quad Qwen3-8B tree T-A & 1.000 & 99.9 {\scriptsize [100, 100]} & 0.2 & 0.8 {\scriptsize [0.2, 1.4]} & 1.5 & 0.999 & 97.8 & 1.9 \\
\quad Qwen3-8B tree T-B & 1.000 & 99.9 {\scriptsize [100, 100]} & 0.3 & 1.1 {\scriptsize [0.4, 2.0]} & 2.2 & 0.999 & 99.2 & 1.7 \\
\bottomrule
\end{longtable}}

\end{document}